\documentclass[11pt]{article}

\newenvironment{acknowledgement}{%
  \begin{abstract}
}{%
  \end{abstract}%
}

\AtBeginDocument{
	\addtocontents{toc}{\normalsize}
}
\pdfoutput=1

\usepackage{amsmath,amssymb,amsfonts,amsthm,amscd,mathrsfs}
 \usepackage{booktabs,geometry,graphicx}
\usepackage{float}
\usepackage{esvect}
\usepackage{xcolor}
\definecolor{darkblue}{rgb}{0.1,0.1,.7}
\usepackage[]{version}
\usepackage[]{graphicx}
\usepackage[]{latexsym}
\usepackage{geometry}
\usepackage[all,cmtip]{xy}

\usepackage[margin=10pt,font=small,labelfont=bf]{caption}
\usepackage{ifthen}
\usepackage{soul}
\usepackage{tikz}
\usetikzlibrary{arrows.meta, positioning}
\usepackage{array,mathrsfs,amsfonts,yfonts,dsfont,bbm,colonequals}
\usepackage[nodisplayskipstretch]{setspace}
\usepackage{dsfont}
\usepackage{cite}
\usepackage{xspace}
\usepackage{empheq}
\usepackage{extarrows}

\usepackage{xcolor}
\usepackage[colorlinks, linkcolor=darkblue, citecolor=darkblue, urlcolor=darkblue, linktocpage]{hyperref} 

\usepackage{subcaption}
\usepackage[utf8]{inputenc}
\usepackage{setspace}
\usepackage{float, graphicx}

\numberwithin{equation}{section}

\newcommand{\be}{\begin{equation}}
\newcommand{\ee}{\end{equation}}
\newcommand{\bea}{\begin{eqnarray}}
\newcommand{\eea}{\end{eqnarray}}
\newcommand{\ba}{\begin{equation}\begin{aligned}}
\newcommand{\ea}{\end{aligned}\end{equation}}

\newcommand{\ket}[1]{|#1\rangle}

\def\m{\mu}

\usepackage{cancel}

\begin{document}
	
	\vspace*{-.6in} \thispagestyle{empty}
	\begin{flushright}
	\end{flushright}
	\vspace{1cm} {\Large
		\begin{center}
			{\bf Particle Production in QFT and CFT from Locality}\\
	\end{center}}
	\vspace{1cm}
	\begin{center}
		{\bf Kausik Ghosh$^a$,} 
            {\bf Nemai Chandra Sarkar$^b$}\\[1cm]
		{
            \small
		{\em ${}^a$\itshape Institut des Hautes \'Etudes Scientifiques, 91440 Bures-sur-Yvette, France}
			
                \small
                	{\em ${}^b$Theory Division, Saha Institute of Nuclear Physics, A CI of Homi Bhaba National Institute, 1/AF, Bidhannagar, Kolkata 700064, India
}

			\normalsize
		}
		
	\end{center}
	
	\begin{center}
		{  \texttt{\ } 
		}
		\\
	\end{center}
	
	\vspace{8mm}
	
	\begin{abstract}
\vspace{2mm}
We study the locality constraints that follow from crossing-symmetric dispersion relations, and ask how much spectral data they force. An infinite family of these constraints can be resummed into a generating function. Its singularities come from the large-spin tails of the spectrum and must cancel, which relates different parts of the spectrum to each other. For the $S$-matrix, the elastic two-particle contribution produces a nonvanishing singularity that it cannot cancel by itself. In massive $\lambda\phi^4$ theory the compensating contribution is supplied precisely by the $2\to4$ cut, including its exponential large-spin behaviour and the value of the singular coefficient. In CFT, the same constraints relate low-twist data to higher multi-twist sectors. In the Wilson-Fisher theory we determine the twist-four data entering at $O(\epsilon^4)$ and $O(\epsilon^5)$ from locality alone, up to one constant at each order, and find their closed forms. At $O(\epsilon^6)$ in this theory, and in $\mathcal N=4$ SYM at two loops, locality requires new multi-twist towers. This gives a unified view of multiparticle production in QFT and of the need for higher multi-twist operators in CFT.
\end{abstract}
	\vspace{2in}

	\newpage
	
	{
		\setlength{\parskip}{0.05in}
		\tableofcontents
		\renewcommand{\baselinestretch}{1.0}\normalsize
	}
	
	
	\setlength{\parskip}{0.1in}
 \setlength{\abovedisplayskip}{15pt}
 \setlength{\belowdisplayskip}{15pt}
 \setlength{\belowdisplayshortskip}{15pt}
 \setlength{\abovedisplayshortskip}{15pt}
 
	
	\bigskip \bigskip

\section{Introduction}

We have witnessed tremendous progress in our understanding of axiomatic approaches to conformal field theory (CFT). Beginning with the seminal work of \cite{Rattazzi:2008pe}, the numerical conformal bootstrap has been successfully applied to obtain very precise determinations of critical exponents in the three-dimensional Ising and $O(2)$ models, along with many other impressive results in a variety of CFTs \cite{El-Showk:2012cjh,El-Showk:2014dwa,Chester:2019ifh,Chester:2020iyt}. In parallel, the analytical understanding of crossing symmetry has also developed considerably. In higher-dimensional CFTs, an important milestone in this direction was the lightcone bootstrap \cite{Fitzpatrick:2012yx,Komargodski:2012ek, Alday:2016njk, Kaviraj:2015cxa, Kaviraj:2015xsa }. Later Lorentzian inversion formula was proposed for CFTs in general dimension \cite{Caron-Huot:2017vep} and it has put analyticity in spin, in the context of large spin limit, on the firm footing\footnote{Also see \cite{Pal:2022vqc, vanRees:2024xkb} for a rigorous results on spectrum at large spin limit.}. More recently, the analytic functional approach in one dimension has led to a rather precise understanding of what is contained in a single crossing equation, both analytically and numerically \cite{Mazac:2018ycv,Paulos:2019fkw,Ghosh:2025sic}.

Despite these developments, there is still much to understand about the constraints imposed by crossing symmetry in higher-dimensional CFTs. One question which we would like to address in this paper is the following: how much of the spectrum is actually forced by a single crossing equation? In particular, if some low-twist data are given, to what extent are higher multi-twist operators required by crossing and locality? There is a closely related question for the $S$-matrix. Starting with the elastic two-particle sector, can the corresponding locality constraints be satisfied without introducing multiparticle intermediate states?

The motivation for asking this question comes partly from what happens in one-dimensional CFTs. In a large class of one-dimensional bootstrap optimization problems, the extremal solutions admit nonperturbative spectra which asymptotically approach either generalized free bosonic or generalized free fermionic theory. More importantly, the asymptotic density of operators is that of generalized free field theory, rather than the much denser spectrum that one might expect in a generic chaotic theory. This may seem surprising at first. However, there is a simple way of thinking about it. We are imposing crossing symmetry of a single four-point function, whereas defining a complete CFT requires imposing crossing symmetry simultaneously on all of its correlation functions. There is therefore no obvious reason why a single crossing equation should require the full density of states of the theory.

To make this more concrete, consider the four-point function of a scalar field $\phi$ in one dimension,
\begin{equation}
\langle \phi(x_1)\phi(x_2)\phi(x_3)\phi(x_4)\rangle
=
\frac{1}{x_{12}^{2\Delta_\phi}x_{34}^{2\Delta_\phi}}
\sum_{\Delta}C_{\Delta}G_{\Delta}(z).
\end{equation}
Its crossing equation can be expressed in terms of a complete set of analytic functionals as \cite{Mazac:2018ycv}
\begin{equation}
\label{eq:crossing1d}
\sum_{\Delta}C_{\Delta}F_{\Delta}(z)=0
\Longleftrightarrow
\begin{cases}
\displaystyle \sum_{\Delta}C_{\Delta}\beta_n(\Delta)=0,\\[2mm]
\displaystyle \sum_{\Delta}C_{\Delta}\alpha_n(\Delta)=0,
\end{cases}
\qquad n\in\mathbb Z_{\geq0}.
\end{equation}
Thus one can replace the original crossing equation by an infinite set of sum rules. Roughly speaking, in the extremal solutions for which the analytic functional basis is known explicitly, the $\beta_n$ equations control the locations of the operators while the $\alpha_n$ equations determine their OPE coefficients. One should of course be careful with this statement, since the complete extremal solution involves the full infinite system of equations rather than any finite truncation.

A particularly interesting feature of these solutions is that their spectrum is organized around deformations of double-twist operators. Many of them also admit an interpretation in terms of a field theory in $AdS_2$. Upon taking an appropriate flat-space limit, one obtains an integrable $S$-matrix which can be described in terms of CDD factors \cite{Cordova:2022pbl, Ghosh:2025sic}. There is then no particle production,
\begin{equation}
S_{2\to n}=0,
\qquad n>2.
\end{equation}
This gives a useful physical picture of the sparse extremal spectra which appear in the one-dimensional bootstrap.

What should we expect when we go to higher dimensions? Multiparticle cuts in an $S$-matrix have their CFT counterpart in higher multi-twist sectors of the OPE. It is therefore natural to ask whether the higher-dimensional crossing equations contain additional constraints which force such states to appear. Several functional bases have been proposed for higher-dimensional CFTs \cite{Caron-Huot:2020adz, Carmi:2020ekr}, and product functional bases have proved particularly useful for numerical applications \cite{Paulos:2019gtx, Ghosh:2023onl, Ghosh:2026dse }. In this work we instead focus on sum rules which follow from twice-subtracted crossing-symmetric dispersion relations (CSDR)\cite{Gopakumar:2016cpb, Sinha:2020win,Gopakumar:2021dvg,Raman:2021pkf,Chowdhury:2021ynh,Zahed:2021fkp, Chowdhury:2022obp,EliasMiro:2025rqo}.

There are two qualitatively different kinds of sum rules in this formulation. Schematically, one has
\begin{equation}
\sum_{\Delta,\ell}C_{\Delta,\ell}F_{\Delta,\ell}(z,\bar z)=0
\Longrightarrow
\begin{cases}
\displaystyle
\sum_{\Delta,\ell}C_{\Delta,\ell}
M(s=\Delta_\phi/3+n,t)=0,\\[2mm]
\displaystyle
\sum_{\Delta,\ell}C_{\Delta,\ell}
M'(s=\Delta_\phi/3+n,t)=0,\\[2mm]
\displaystyle
\sum_{\Delta,\ell}C_{\Delta,\ell}B_{p-q,q}=0,
\qquad q>p.
\end{cases}
\end{equation}
The first two sets of equations are closely related to the familiar double-zero conditions and play a role analogous to the $\alpha_n$ and $\beta_n$ equations in one dimension. They organize the data of the double-twist families. The last set of equations has a different origin. These are the locality or null constraints which arise because the crossing-symmetric dispersion relation, when expanded term by term, can apparently generate terms which are not allowed in a local Mellin amplitude. Their coefficients must therefore vanish in the complete spectral sum.

This set of equations will be important to us. The locality constraints have a nontrivial spin dependence and start only at nonzero spin $(\ell>1)$. Their direct analogue is therefore absent in one-dimensional CFT, where there is no spin quantum number, and in two-dimensional scattering in quantum field theory (QFT), where there is no angular momentum expansion of the type that appears in higher dimensions. This suggests a possible reason why the one-dimensional extremal solutions can contain purely double-twist like operators and why their flat-space limits can remain integrable, while in higher dimensions additional spectral data may be needed.

In this paper we study this possibility in both QFT and CFT. Our main results can be summarized as follows.
\begin{itemize}
    \item On the $S$-matrix side, we show that the elastic two-particle contribution produces a nonvanishing singularity in the locality generating function as defined below, which it cannot cancel by itself. In massive $\lambda\phi^4$ theory the compensating singularity is supplied precisely by the $2\to4$ cut, including its large-spin exponential behaviour and its singular coefficient.

    \item On the CFT side, the locality constraints relate the low-twist data to higher multi-twist sectors. In the Wilson--Fisher theory, the twist-two data determine the complete large-spin expansion of the twist-four data at $O(\epsilon^4)$, up to a single constant left free by a zero of the locality kernel. Earlier determinations relied on an additional transcendentality assumption \cite{Alday:2017zzv}. At $O(\epsilon^5)$ we obtain the twist-four data in closed form, again up to one constant. At $O(\epsilon^6)$ the twist-two and twist-four data alone cannot satisfy the locality equations, and twist-six operators are required. To our knowledge both twist-4 data at $O(\epsilon^5)$ and the analysis at $O(\epsilon^6)$ are new.

    \item For the stress-tensor multiplet in $\mathcal N=4$ supersymmetric Yang-Mills (SYM) theory at one loop in supergravity, locality fixes the leading large-spin behaviour of every double-trace tower. The data it leaves free are precisely the ones that encode operator mixing. At two loops the double traces alone are again inconsistent, and locality requires new towers, which we identify with triple-trace operators.

    \item Finally, we comment on the implications of these constraints for numerical bootstrap problems. In the outlook we discuss correlators with operators below the double-twist threshold. For $\langle\phi^2\phi^2\phi^2\phi^2\rangle$ in the Wilson--Fisher theory, the locality predictions agree with an independent one-loop computation. Applications to gravitational scattering and to the long-range Ising model are presented in appendices.
\end{itemize}
Let us explain the basic idea before going into the details. A local crossing-symmetric amplitude (or the correlation functions in CFT) can be expanded as $\sum_{p,q\geq0}W_{p,q}\,x^py^q$ in the crossing-symmetric variables $x$ and $y$ defined in Section~\ref{sec:CSDR}. The crossing-symmetric dispersion relation, expanded term by term, can also produce negative powers of $x$. Their coefficients must vanish, which gives rise to the locality constraints
\begin{equation}
W_{-r,m}=0,\qquad m>r\geq1 .
\end{equation}
Each $W_{-r,m}$ is a spectral sum, i.e. over the CFT data of an exchanged primary operator in a CFT, or the partial-wave data in the $S$-matrix problem. We will mostly use the family $r=1$, for which the kernels simplify considerably:
\begin{equation}
W_{-1,m}=\sum_{\ell\geq 2m-2}C_\ell\,B^{(\ell)}_{m-1,m}=0,\qquad m\geq2,
\end{equation}
$B^{(\ell)}_{m-1,m}$ is defined in \eqref{eq: B-definition}. The important point is that the lower end of the spin sum moves with $m$: it starts at $\ell=2m-2$.

Instead of studying these equations for one value of $m$ at a time, we combine them into a generating function,
\begin{equation}
\mathcal G(y)=\sum_{m=2}^{\infty}y^m\,W_{-1,m}.
\end{equation}
In the common domain of convergence we can interchange the sums over $m$ and the CFT/QFT data  and perform the sum over $m$ explicitly. We are then left with a function of $y$ which must vanish,
\begin{equation}
\mathcal G(y)=0.
\end{equation}
This simple rewriting is useful because the large-spin expansion of the spectral sum generates singularities in the complex $y$ plane. Since the full function is zero, these singularities cannot remain independently: they have to cancel among different parts of the spectrum. This gives us a way of turning the locality equations around. Rather than asking whether a given complete spectrum satisfies the null constraints, we can start with the part of the spectrum which is already known and ask what additional data are required to cancel the singularities that it produces. In CFT, the known part may be a low-twist family and the unknown part a higher multi-twist family. In the $S$-matrix, the known contribution can be the elastic two-particle cut and the missing contribution can come from multiparticle intermediate states.

The QFT example makes this mechanism particularly transparent. The purely elastic contribution produces a definite nonvanishing singularity in the locality generating function. The full hierarchy of locality constraints then determines the crossing orbit on which the compensating absorptive contribution has to appear. In $\lambda\phi^4$ theory this contribution is precisely provided by the $2\to4$ cut, including the required large-spin exponential behavior and the cancellation of the leading singular coefficient. We stress that the location of multiparticle threshold singularities and their relation to large-spin asymptotics are also known from the standard analyticity and Froissart-Gribov analysis. Here, instead, the argument runs the other way: starting from the elastic sector, the multiparticle contribution appears as the additional spectral data required for the locality equations to close.

On the CFT side we will see the same logic in a different language. Starting with the lower-twist data, locality generates equations for the averaged data of the higher multi-twist families\footnote{This phenomena was shown in position space conformal bootstrap \cite{Simmons-Duffin:2016wlq, Khansari:2026drs}. Our tool is different and it is democratic in spacetime dimension or external dimension.}. In favorable cases these equations can determine not only the leading large-spin behavior but also subleading information, up to the finite-spin ambiguities which locality by itself cannot resolve. This gives a common way of looking at particle production in the $S$-matrix and the appearance of higher multi-twist operators in CFT.

The rest of the paper is organized as follows. In Section~\ref{sec:CSDR} we review the crossing-symmetric dispersion relation and the origin of the locality constraints. In Section~\ref{sec:QFT} we resum the family $W_{-1,m}$ into a generating function, and show that in massive $\lambda\phi^4$ theory the elastic contribution requires the $2\to4$ cut. Section~\ref{sec:CFT} applies the same machinery to CFT. We determine the twist-four data of the Wilson--Fisher theory at $O(\epsilon^4)$ and $O(\epsilon^5)$, show that twist-six operators are required at $O(\epsilon^6)$, and analyse the stress-tensor correlator of $\mathcal N=4$ SYM at one and two loops. Section~\ref{sec:numerics} comments on the numerical bootstrap, and Section~\ref{sec:outlook} discusses further directions, including correlators with operators below the double-twist threshold. The appendices contain the exact Mack polynomial and its large-spin expansion, the saddle-point analysis used in Section~\ref{sec:QFT}, and applications to gravitational scattering and to the long-range Ising model.

\section{Crossing symmetric dispersion relations} \label{sec:CSDR}
In this section, we review  the crossing-symmetric dispersion relation \cite{Auberson:1972prg,Sinha:2020win}. For CFT correlators we work in Mellin space, which plays the role of momentum space for conformal correlators. Our main interest in this paper is the locality constraints obtained from the
crossing-symmetric dispersion relation. Nevertheless, for completeness we
also review its local formulation, which separates the regular part of the
amplitude from the spurious negative powers of \(x\). This formulation gives
both the locality constraints studied below and the Polyakov conditions
constraining the double-twist data. In carrying out this separation, we find
that the prescription of \cite{Song:2023quv} requires an additional
\(x^{-1}\) contribution in the general kernel. We record this correction
here, although a systematic study of the resulting Polyakov conditions will
be presented separately. For identical scalars we write $\langle\phi\phi\phi\phi\rangle=\mathcal G(u,v)/(x_{12}^{2\Delta_\phi}x_{34}^{2\Delta_\phi})$ and define the Mellin amplitude through
\begin{equation}
\mathcal G(u,v)=\int[ds][dt]\;u^{s}\,v^{t-\Delta_\phi}\;
\Gamma^2(\Delta_\phi-s)\,\Gamma^2(\Delta_\phi-t)\,\Gamma^2(\Delta_\phi-u)\;\mathcal M(s,t),
\qquad s+t+u=2\Delta_\phi ,
\label{eq:Mellin-def}
\end{equation}
with $[ds]=\frac{ds}{2\pi i}$, where the disconnected part of $\mathcal G$, which has no Mellin representation, is understood to be removed. It is convenient to shift to variables that sum to zero,
\begin{equation}
s_1=s-\frac{\mu}{3},\qquad s_2=t-\frac{\mu}{3},\qquad s_3=u-\frac{\mu}{3},\qquad s_1+s_2+s_3=0,
\end{equation}
with $\mu=2\Delta_\phi$. The measure in \eqref{eq:Mellin-def} is then $\prod_i\Gamma^2(\frac{\Delta_\phi}{3}-s_i)$, which is manifestly crossing symmetric. An exchanged operator of twist $\tau$ gives poles at $s=\frac\tau2+k$, $k=0,1,2,\dots$, i.e.\ at $s_1=\frac\tau2+k-\frac{2\Delta_\phi}{3}$. One of the important benefits of Mellin variables is that the flat-space limit is easy to take. The dispersion relation below therefore applies equally to the $S$-matrix, with $s,t,u$ the Mandelstam variables and $\mu=4m^2$.
 The crossing-symmetric dispersion relation is constructed by considering the cubic hypersurfaces
\begin{equation}
    (s_{1}(z)-a)(s_{2}(z)-a)(s_{3}(z)-a)=-a^3
\end{equation}
where $a$ is a real parameter. The variables $(s_i)$'s admit the parametrization 
\begin{equation}
    s_{k}(z,a)=a-\frac{a(z-z_{k})^3}{(z^3 -1)}, ~~~k=1,2,3
\end{equation}
with $z_{k}$ denoting cubic roots of unity. It is convenient to introduce the crossing-symmetric variables
\begin{equation} \label{eq: xy definition}
    x=-(s_{1}s_{2}+s_{2}s_{3}+s_{3}s_{1}),~~~~~~  y=-s_{1}s_{2}s_{3},
\end{equation}
in terms of which the parameter $a$ is simply $y/x$. In terms of these crossing-symmetric variables, the AK dispersion relation takes the form

\begin{equation}\label{para_dis_si}
\begin{split}
&\mathcal{M}(s_1,s_2)=f_{0}+\frac{f_{1}(a)}{9~a}\left(z_{1} s_1+z_{2} s_2+z_{3} s_3\right)-\frac{f_{2}(a)}{9~a}\left(\frac{s_1}{z_{1}}+\frac{s_2}{z_{2}}+\frac{s_3}{z_{3}}\right)\\
&+\frac{\left(s_1 / z_{1}+s_2 / z_{2}+s_3 / z_{3}\right)^2}{9~a~\left(z_{1} s_1+z_{2} s_2+z_{3} s_3\right) \pi}\left\{\int_{\frac{2\mu}{3}}^{\infty} d\sigma\left(\frac{9a^2}{\sigma^2}\right)\Big[K_{+}\left(\sigma ; s_1, s_2, s_3\right) A_{1}\left(\sigma, s_{+}\left(\sigma, \eta\right)\right)\right.\\
&\left.+K_{-}\left(\sigma ; s_1, s_2, s_3\right) A_{1}\left(\sigma, s_{-}\left(\sigma, \eta\right)\right)\Big]\right.\\
&\left.+\int_{\frac{2\m}{3}}^{\infty} d s_2^{\prime}\left[1^{\prime}\to 2^{\prime} ;(123)\to(2 3 1)\right]+\int_{\frac{2\m}{3}}^{\infty} d s_3^{\prime}\left[1^{\prime}\to 3^{\prime} ;(123)\rightarrow(312)\right]\right\}
\end{split}
\end{equation}
with 
\begin{equation}
\begin{split}\label{eq:Ks2}
&s_{\pm}\left(\sigma, \eta\right)=\sigma\frac{-1\pm\sqrt{1+4\eta}}{2}\\
&\begin{aligned}
K_{\pm}\left(\sigma ; s_1, s_2, s_3\right)=& \frac{2 \sigma-3 a}{2(\sigma)^{2}}\left[1 \pm i \frac{3 \sqrt{3}~a}{2\sigma -3 a}\left(\frac{\sigma-a}{\sigma+3 a}\right)^{1 / 2}\right] \\
& \times\left(z_{1} s_1+z_{2} s_2+z_{3} s_3\right)\left[z_{1} s_1+z_{2} s_2+z_{3} s_3+\left(\frac{s_1}{z_{1}}+\frac{s_2}{z_{2}}+\frac{s_3}{z_{3}}\right) \frac{1}{z_{\pm}^{\prime}\left(\sigma, a\right)}\right]^{-1}
\end{aligned}\\
&z_{\pm}^{\prime}\left(\sigma, a\right)=-\frac{1}{2 ~\sigma}\left\{\left(\sigma-3 a\right) \mp i\left[3\left(\sigma-a\right)\left(\sigma+3 a\right)\right]^{1 / 2}\right\}
\end{split}
\end{equation}
where, $\eta=\frac{a}{\sigma-a}$. A term-by-term expansion of the dispersive contribution at small \(x\) and
\(y\), with \(a=y/x\) fixed, generates negative powers of \(x\). These terms
must cancel in the complete spectral sum because they are absent from a local
Mellin amplitude. The local formulation of \cite{Song:2023quv} was introduced
to separate these terms from the regular part of the amplitude. We now review
this construction and derive the \(x^{-1}\) correction.
\begin{equation}\label{songDR1}
    \mathcal{M}(s_{1},s_{2})=f(a)+\frac{1}{2\pi}\int \frac{d\sigma}{\sigma}\left(\bar{K}^{+}_{1}(\sigma;\mathbf{s})\mathcal{A}_{1}(\sigma,s_{+}(\sigma,\eta))+\bar{K}^{-}_{1}(\sigma;\mathbf{s})\mathcal{A}_{1}(\sigma,s_{-}(\sigma,\eta))+(231)+(321)\right)
\end{equation}
where $\mathbf{s}\equiv \{s_1 , s_2 , s_3\}$
\begin{equation}\label{realpart:kernel}
    \begin{split}
        \bar{K}^{\pm}_{i}(\sigma;\mathbf{s})&=\frac{1}{\sigma x-y-\sigma^3}\Bigg[\left((2\sigma x-3y)\left(\frac{1}{3}+\frac{s_i (\sigma-a)}{2\sigma^2}\right)+\frac{\sigma a}{6y}(s_{i+1} -s_{i+2})w\right)\\
        &\pm\frac{\sigma}{s_{+}-s_{-}}\left(\frac{w}{3}+\frac{\sigma a}{2y}s_{i}w-\frac{x(s_{i+1} -s_{i+2})}{6}(3a/\sigma-2)(1+3a/\sigma)\right)\Bigg]
    \end{split}
\end{equation}
    
where, $w=-(s_1 -s_2)(s_2 - s_3)(s_3 -s_1)$ and $s_{\pm}=s_{\pm}(\sigma,\eta)$.
This dispersion relation is valid only for real values of Mellin variables. The full AK dispersion relation \eqref{para_dis_si} and \eqref{songDR1} exhibit spurious singularities. These singularities are known to violate locality \cite{Sinha:2020win}, and must therefore be removed to obtain the physical amplitude. To this end, \cite{Song:2023quv} proposed a regularization prescription that eliminates the negative powers of  $x$ in the dispersive contribution. In particular, one considers
\begin{equation}\label{regularization}
     R\equiv \mathcal{R}\left\{\sum^{3}_{i=1}\left(\bar{K}^{+}_{i}(\sigma;\mathbf{s})\mathcal{A}_{i}(\sigma,s_{+}(\sigma,\eta))+\bar{K}^{-}_{i}(\sigma;\mathbf{s})\mathcal{A}_{i}(\sigma,s_{-}(\sigma,\eta))\right)\right\}
 \end{equation}
 where, $\mathcal{R}\left\{...\right\}$ denotes the formal regularization prescription in which terms containing negative powers of $x$ are removed, as proposed in \cite{Song:2023quv}. In particular, applying this prescription to \eqref{songDR1}, leads to the singularity-free dispersion relation of Eq. (12) in \cite{Song:2023quv}. We perform numerical checks for the amplitude in the 
$O(3)$ model and find that the pole expansion derived from that dispersion relation does not agree with the actual amplitude. We find that agreement with the actual amplitude is restored only if the $\frac{1}{x}$ contribution is retained in the regularization procedure, rather than being discarded along with the other negative powers of $x$. To obtain a closed-form expression for the kernel incorporating this correction, we carry out computations analogous to those in \cite{Song:2023quv}. 
For convenience we separate the $x$-independent and $x$-dependent terms inside the square brackets in \eqref{realpart:kernel} and write 
\begin{equation}\label{realpart:kernel 2}
    \bar{K}^{\pm}_{i}(\sigma;\mathbf{s})=H_{0}(\sigma;\mathbf{s})\left(\bar{K}^{\pm,(0)}_{i}(\sigma;\mathbf{s})+x\bar{K}^{\pm,(1)}_{i}(\sigma;\mathbf{s})\right)
\end{equation}
where
\begin{equation}
    \begin{split}
        H_{0}(\sigma;\mathbf{s})&=\frac{1}{\sigma x-y-\sigma^3}\\
        \bar{K}^{\pm,(0)}_{i}(\sigma;\mathbf{s})&=\frac{\sigma a}{6 y}(s_{i+1} -s_{i+2})w-3 y\left(\frac{1}{3}+\frac{s_i (\sigma-a)}{2 \sigma^2}\right)\pm\frac{\sigma}{s_{+}-s_{-}}\left(\frac{w}{3}+\frac{\sigma a}{2 y}s_{i}w\right)\\
         \bar{K}^{\pm,(1)}_{i}(\sigma;\mathbf{s})&=2\sigma \left(\frac{1}{3}+\frac{s_{i}(\sigma-a)}{2\sigma^2}\right)\pm\frac{\sigma}{s_{+}-s_{-}}\left(-\frac{(s_{i+1} -s_{i+2})}{6}(3a/\sigma -2)(1+3a/\sigma)\right).
    \end{split}
\end{equation}
We define the action of the regularized multiplication by $a$ on a regular function  $f(x,y)$, through
\begin{equation}
    \hat{a}f(x,y)=\mathcal{R}\left\{af(x,y)\right\}.
\end{equation}
This operation lowers the power of $x$ by one while introducing a factor of $y$. In particular, on the basis $\ket{n}\equiv x^n$, it acts as $\hat{a}\ket{n}=y\ket{n-1}$ with $\hat{a}\ket{0}=0$.
We begin by expanding the kernel $H_{0}(\sigma;\mathbf{s})$ as a power series in $x$
\begin{equation}
    H_0(\sigma;\mathbf{s})=-\frac{1}{\sigma^3+y}\sum_{m=0}^{\infty}
\left(\frac{\sigma}{\sigma^3+y}\right)^m x^m.
\end{equation}
Consequently, acting with $\hat a^n$ gives
\begin{equation}\label{sum:n to inf}
    \begin{split}
        \hat{a}^{n}H_0(\sigma;\mathbf{s})=-\frac{1}{\sigma^3 +y}\sum^{\infty}_{m=0}\left(\frac{\sigma}{\sigma^3 +y}\right)^{m} \hat{a}^{n} x^{m}.
    \end{split}
\end{equation}
In the regularization prescription of \cite{Song:2023quv}, all terms involving negative powers of $x$ are discarded.  Accordingly, the summation is performed from $m=n$ to infinity. In the present analysis, however, we retain the contribution proportional to  $\frac{1}{x}$  which requires extending the lower limit of the summation to $m=n-1$. We therefore obtain
\begin{equation}\label{sum:n-1 to inf}
    \hat{a}^{n}H_0(\sigma;\mathbf{s})
    =\frac{1}{x}\left(\frac{\sigma^3 +y}{\sigma}\right)\left(\frac{\sigma y}{\sigma^3 +y}\right)^{n} H_{0}(\sigma;\mathbf{s}).
\end{equation}
A similar consideration applies to terms containing an additional factor of $x$ of the form $xH_{0} (\sigma;\mathbf{s})f(x,y)$, which also occur in the kernel. For such terms, retaining the $\frac{1}{x}$ contribution requires shifting the lower limit of the summation in \eqref{sum:n to inf}  further to $m=n-2$. This gives
\begin{equation}\label{sum:n-2 to inf}
    \hat{a}^{n}xH_{0}(\sigma;\mathbf{s})
    =\frac{1}{x}\left(\frac{\sigma^3 +y}{\sigma}\right)^{2}\left(\frac{\sigma y}{\sigma^3 +y}\right)^{n} H_{0}(\sigma;\mathbf{s}).
\end{equation}
These results suggest the following replacement rules:
\begin{equation}\label{rule:1}
    F_{0}(\hat{a},y)H_{0}(\sigma;\mathbf{s})=\frac{1}{x}\left(\frac{\sigma^3 +y}{\sigma}\right)F_{0}\left(\frac{\sigma y}{\sigma^3 +y},y\right) H_{0}(\sigma; \mathbf{s})
\end{equation}
and 
\begin{equation}\label{rule:2}
    F_{1}(\hat{a},y) \;x\;H_{0}(\sigma;\mathbf{s})=\frac{1}{x}\left(\frac{\sigma^3 +y}{\sigma}\right)^{2}F_{1}\left(\frac{\sigma y}{\sigma^3 +y},y\right) H_{0}(\sigma; \mathbf{s}).
\end{equation}
Using the decomposition in \eqref{realpart:kernel 2} we can express the integrand of the dispersion  \eqref{songDR1} as
\begin{equation}\label{integrand}
    \mathcal{I}=\sum^{3}_{i=1,\alpha=\pm}H_{0}(\sigma;\mathbf{s}) \left(\bar{K}^{\alpha,(0)}_{i}(\sigma;\mathbf{s})+x\bar{K}^{\alpha,(1)}_{i}(\sigma;\mathbf{s})\right) \mathcal{A}_{i}(\sigma;s_{\alpha}(\sigma;\eta)).
\end{equation}
Comparing this expression with the replacement rules \eqref{rule:1} and \eqref{rule:2}, we identify  $\bar{K}^{\pm,(0)}_{i}(\sigma;\mathbf{s})\mathcal{A}_{i}(\sigma;s_{\pm}(\sigma;\eta))$ with the function $F_{0}(a,y)$ and $\bar{K}^{\pm,(1)}_{i}(\sigma;\mathbf{s})\mathcal{A}_{i}(\sigma;s_{\pm}(\sigma;\eta))$ with the function $F_{1}(a,y)$. Applying these rules, we discard all terms containing negative powers of $x$ except for the contribution proportional to $\frac{1}{x}$. The resulting expression for the regularized kernel is
\begin{equation}
    \begin{split}
        K^{\pm}_{i}(\sigma,\mathbf{s})&=\frac{1}{\sigma x-y-\sigma^3}\Bigg[\frac{1}{x}\left(\frac{\sigma^3 +y}{\sigma}\right)\Bigg(\frac{\sigma^2}{6 (\sigma^3 +y)}(s_{i+1} -s_{i+2})w-3y\left(\frac{1}{3}+\frac{\sigma^2 s_i}{2(\sigma^3 +y)}\right)\\
        &\pm\frac{\sigma}{\Tilde{s}_{+}-\Tilde{s}_{-}}\left(\frac{w}{3}+\frac{\sigma^2 w s_i }{2 (\sigma^3 +y)}\right)\Bigg)
        +\frac{1}{x}\left(\frac{\sigma^3 +y}{\sigma}\right)^2 \Bigg(2 \sigma\left(\frac{1}{3}+\frac{\sigma^2 s_i}{2 (\sigma^3 +y)}\right)\\
        &\pm\frac{\sigma}{\Tilde{s}_{+}-\Tilde{s}_{-}}\left(\frac{s_{i+1} -s_{i+2}}{6}\frac{(2\sigma^3 -y)(4y+\sigma^3)}{(\sigma^3 +y)^2}\right) \Bigg)\Bigg]
    \end{split}
\end{equation}
where $\Tilde{s}_{\pm}=s_{\pm}(\sigma,y/\sigma^3)$, for $i=1,2,3$ with the cyclic condition $i+1=1$ for $i=3$. \\ 
We now turn to an important subtlety associated with retaining the
\(\frac{1}{x}\) contribution. As is evident from
\eqref{sum:n-1 to inf}, for \(n=0\), the formally extended summation over
\(m\) would begin at \(m=-1\). Similarly, according to
\eqref{sum:n-2 to inf}, the formal lower limits for terms involving \(xH_0\)
are:
\begin{itemize}
    \item For \(n=0\), the summation would begin at \(m=-2\).
    \item For \(n=1\), the summation would begin at \(m=-1\).
\end{itemize}
However, the original power-series expansion of \(H_0\) contains only
non-negative powers of \(x\), so the index \(m\) must be non-negative. These
negative-index terms are artifacts of extending the compact summation
formulas and must therefore be subtracted. We first consider the term  $H_{0}(\sigma;\mathbf{s})F_{0}(a,y)$. Expanding $H_{0}(\sigma;\mathbf{s})$ in powers of $x$ and $F_{0}(a,y)$ in powers of $a$, we obtain
\begin{equation}
    H_{0}(\sigma;\mathbf{s})F_{0}(a,y)=\left(-\frac{1}{\sigma^3 +y}\sum^{\infty}_{m=0}\left(\frac{\sigma}{\sigma^3 +y}\right)^{m} x^{m }\right)\left(\sum^{\infty}_{n=0} \left.\frac{ F^{(n)}_{0}(a,y)}{n!}\right|_{a=0}a^{n}\right)
\end{equation}
where, $\left.\frac{ F^{(n)}_{0}(a,y)}{n!}\right|_{a=0}$ denotes the $n$-th derivative of $F_{0}(a,y)$ with respect to $a$. The additional contribution corresponding to $n=0$ and $m=-1$ is $-\frac{F_{0}(0,y)}{x \sigma}$. Next, consider the term $x H_{0}(\sigma;\mathbf{s})F_{1}(a,y)$. Its expansion takes the form
\begin{equation}
    H_{0}(\sigma;\mathbf{s})\;x\;F_{1}(a,y)=\left(-\frac{1}{\sigma^3 +y}\sum^{\infty}_{m=0}\left(\frac{\sigma}{\sigma^3 +y}\right)^{m} x^{m+1}\right)\left(\sum^{\infty}_{n=0} \left.\frac{ F^{(n)}_{1}(a,y)}{n!}\right|_{a=0}a^{n}\right).
\end{equation}
In this case, the additional contributions arise from the following combinations of $n$ and $m$:
\begin{itemize}
    \item For $n=0$, the terms with $m=-2$ and $m=-1$ give, respectively,
    $-\frac{\sigma^3 +y}{x \sigma^2} F_{1}(0,y)$ and $-\frac{1}{\sigma} F_{1}(0,y)$.
    \item for $n=1$, the term with $m=-1$ gives  $-\frac{y}{x\sigma}F^{(1)}_{1}(0,y)$. 
\end{itemize}
Subtracting these additional contributions, we arrive at the following dispersion relation:
\begin{equation}\label{ourDR}
    \begin{split}
        \mathcal{M}(s_{1},s_{2})&=f(a)+\frac{1}{2\pi}\sum^{3}_{i=1}\int \frac{d\sigma}{\sigma}\Bigg[\left(K^{+}_{i}(\sigma;\mathbf{s})\mathcal{A}_{i}(\sigma,\Tilde{s}_{+})+K^{-}_{i}(\sigma;\mathbf{s})\mathcal{A}_{i}(\sigma,\Tilde{s}_{-})\right)\\
        &-\left(\mathcal{K}^{+}_{i} \mathcal{A}_{i}(\sigma,s_{+}(\sigma,0))+\mathcal{K}^{-}_{i} \mathcal{A}_{i}(\sigma,s_{-}(\sigma,0))\right)\\
        &-\frac{y}{x\sigma}\left(-\bar{K}^{+(1)}_{i}(\sigma;\mathbf{s})|_{a=0}\left.\frac{\partial \mathcal{A}_{i}(\sigma,s_{+}(\sigma,\eta))}{\partial a}\right|_{a=0}-\bar{K}^{-(1)}_{i}(\sigma;\mathbf{s})|_{a=0}\left.\frac{\partial \mathcal{A}_{i}(\sigma,s_{-}(\sigma,\eta))}{\partial a}\right|_{a=0}\right)\Bigg]
    \end{split}
\end{equation}
where,
$\mathcal{K}^{\pm}_{i}=-\left(\frac{\sigma^3 +y}{x\sigma^2}+\frac{1}{\sigma}\right)\bar{K}^{\pm(1)}_{i}(\sigma;\mathbf{s})|_{a=0}-\frac{1}{x\sigma}\bar{K}^{\pm(0)}_{i}(\sigma;\mathbf{s})|_{a=0}-\frac{y}{x\sigma}\left.\frac{\partial \bar{K}^{\pm(1)}_{i}(\sigma;\mathbf{s})}{\partial a}\right|_{a=0}$.\\
Equation~\eqref{ourDR} is the corrected local representation before imposing
full crossing symmetry. The numerical tests supporting this observation are presented in Appendix~\ref{numericaltest}. We compare the pole expansions obtained from the singularity-free dispersion relation of \cite{Song:2023quv} and from our corrected dispersion relation with the exact $O(3)$ Mellin amplitudes. While the former fails to reproduce the exact amplitudes, the latter shows excellent agreement for all three $O(3)$ representations considered. We now specialize it to identical external operators.
In this case the three channel discontinuities are related by crossing, and
the channel sum simplifies considerably. We have
\begin{equation}
\mathcal{A}_1(s_1,s_2)=\mathcal{A}_2(s_1,s_2)=\mathcal{A}_3(s_1,s_2)=\mathcal{A}(s_1,s_2).
\end{equation}
So, the above dispersion relation simplify to take the following form,
\begin{equation}\label{eq:CSDR-symmetric}
    \mathcal{M}(s_1,s_2)= \alpha_0+\frac{1}{\pi} \int \frac{d \sigma}{\sigma} \bigg(\frac{(2\sigma^3+s_1 s_2 s_3)\mathcal{A}\left(\sigma,s_+(\sigma,-s_1 s_2 s_3/\sigma^3)\right)}{(\sigma-s_1)(\sigma-s_2)(\sigma-s_3)}-2\mathcal{A}(\sigma,0)\bigg).
\end{equation}
The dispersion relation \eqref{eq:CSDR-symmetric} expresses the amplitude
entirely in terms of its absorptive part. Expanding both sides around
$x=y=0$ therefore turns it into an infinite set of sum rules for the
spectrum, which come in two kinds. The first kind constrains the regular part
of the amplitude. In a CFT these are the Polyakov conditions,
\begin{equation}
\mathcal M\Big(s_1=\frac{\Delta_\phi}{3}+p,\;s_2\Big)=0,\qquad p\in\mathbb Z_{\geq0},
\label{eq:Polyakov}
\end{equation}
which organise the data of the double-twist families. In QFT the same
expansion gives sum rules for the Wilson coefficients of the low-energy
amplitude. The second kind has a different origin. Term by term, the
expansion of the dispersion relation can produce negative powers of $x$,
which are not allowed in a local amplitude. Their coefficients must therefore
vanish in the complete spectral sum. These locality constraints are the
subject of this paper. We leave the Polyakov conditions and the sum rules for
the Wilson coefficients to a separate publication \cite{GhoshSarkar:InPreparation}, and turn now to the
locality constraints, starting with QFT.

\section{Locality in Quantum Field Theory}\label{sec:QFT}
A local crossing-symmetric amplitude admits an expansion containing only nonnegative powers of $x$,
\begin{equation}
   T(s,t)=\sum_{p,q\geq0} W_{p,q}\, x^p y^q ,
\end{equation}
so the coefficients of the negative powers generated by the dispersion relation must vanish.  These locality constraints are the crossing-symmetric counterpart of the null constraints obtained from fixed-$t$ dispersion relations \cite{Tolley:2020gtv,Caron-Huot:2020cmc,Arkani-Hamed:2020blm,Bellazzini:2020cot}. Using the inversion formula, the expansion coefficients can be written as \cite{Sinha:2020win}
\begin{equation}
    W_{n-m,m}=\int_{2\mu/3}^{\infty} \frac{d\sigma}{\sigma}\,\Phi(\sigma)\sum_{\ell \,\text{even}}(2\ell+2\alpha)\,\hat{a}_\ell(\sigma)\,B^{(\ell)}_{n,m}(\sigma),
\end{equation}
where $\alpha=\frac{d-3}{2}$, $\hat a_\ell(\sigma)$ are the absorptive parts of the partial waves, and $\Phi(\sigma)>0$ is the kinematic factor of \cite{Sinha:2020win}. Locality requires $W_{n-m,m}=0$ for $m>n$. We focus on the family $W_{-1,m}$ and therefore set $n=m-1$. In this case the kernel simplifies to
\begin{equation} \label{eq: B-definition}
    B^{(\ell)}_{m-1,m}(\sigma)=\frac{1}{\pi \sigma^{3m-2}}
    \left[
    -\frac{(4\xi_0)^{m-1}}{(m-1)!}\,p^{(m-1)}_{\ell}(\xi_0)
    +2\frac{(4\xi_0)^m}{m!}\,p^{(m)}_{\ell}(\xi_0)
    \right],
    \qquad
    \xi_0=\eta_0(\sigma)^2,\quad \eta_0(\sigma)=\frac{\sigma}{\sigma-2\mu/3},
\end{equation}
where $p^{(m)}_{\ell}(\xi_0)=\partial_\xi^m\,C^{(\alpha)}_{\ell}(\sqrt{\xi})\big|_{\xi=\xi_0}$ are the derivatives of the Gegenbauer polynomial. We now introduce the generating function
\begin{equation}
    \mathcal{G}(y)=\sum_{m=2}^{\infty}y^m\, W_{-1,m}.
\end{equation}
The sum over $m$ can be performed exactly. With $v=y/\sigma^3$ and
\begin{equation}
    F_{\ell,\sigma}(v)=C^{(\alpha)}_\ell\big(\eta_0(\sigma)\sqrt{1+4v}\big),
\end{equation}
the Taylor expansion of $F_{\ell,\sigma}$ in $v$ resums the derivatives, and we obtain
\begin{equation}
\sum_{m\geq 2} \frac{y^{m}}{\sigma^{3m-2}}
\left[
-\frac{(4\xi_0)^{m-1}}{(m-1)!}\,p^{(m-1)}_{\ell}(\xi_0)
+2\frac{(4\xi_0)^m}{m!}\,p^{(m)}_{\ell}(\xi_0)
\right]
=\sigma^2
\Big[
(2-v)\big(F_{\ell,\sigma}(v)-F_{\ell,\sigma}(0)\big)
-2v\,F'_{\ell,\sigma}(0)
\Big].
\end{equation}
Consequently,
\begin{equation}
    \mathcal{G}(y)
    =
    \frac{1}{\pi}
    \int_{2\mu/3}^{\infty}
    d\sigma\,\sigma\,\Phi(\sigma)
    \sum_{\ell\,\mathrm{even}}
    (2\ell+2\alpha)\,\hat{a}_\ell(\sigma)
    \Big[
    (2-v)\big(F_{\ell,\sigma}(v)-F_{\ell,\sigma}(0)\big)
    -2v\,F'_{\ell,\sigma}(0)
    \Big],
    \qquad v=\frac{y}{\sigma^3}.
\end{equation}
Locality requires, within the common domain of convergence,
\begin{equation}
\label{eq:locality generating QFT}
    \mathcal{G}(y)=0.
\end{equation}
By analytic continuation this identity must continue to hold wherever both sides admit continuation. Therefore any nonanalyticity generated on the left-hand side must cancel in the full spectral sum. The nontrivial large-spin singularities in the generating variable are controlled by the $(2-v)F_{\ell,s}(v)$ term. The subtraction terms do not shift the large-spin convergence boundary. As we show below, cancellation of these singularities imposes constraints on the inelastic part of the absorptive amplitude and hence on particle production.

\subsection{Nonvanishing of the purely elastic locality singularity}

We now show that the elastic contribution by itself produces a nonvanishing singularity in the locality generating function. For simplicity, we specialize to $d=4$, where $\alpha=1/2$, the scattering amplitude can be expanded as follows,
\begin{equation}
    T(s,\eta)=16\pi \sum_\ell (2\ell+1)f_{\ell}(s)P_{\ell}(\eta),\qquad \eta=\cos\theta=1+\frac{2t}{s-4m^2}.
\end{equation}
 Here $\eta$ denotes the scattering angle variable. The nearest crossed $(t)$-channel two-particle threshold occurs at, $\eta_1(s)=\frac{s+4M^2}{s-4M^2}$. Consequently, provided the corresponding threshold coefficient is non-zero, the Froissart-Gribov representation \cite{Froissart:1961ux,Gribov:1961fr} gives the large-spin behaviour of the partial waves (see also \cite{Correia:2020xtr}),
\begin{equation}
f_\ell(s)=C_f(s)\ell^{-2}\left(\lambda(\eta_1)\right)^{-\ell},\qquad \lambda(\eta)=\eta+\sqrt{\eta^2-1}.
\end{equation}
The elastic unitarity \cite{Mandelstam:1958xc} then gives us
\begin{align}
\hat a_\ell^{\rm el}(s)
&=
C_{\rm el}(s)\ell^{-4}\lambda(\eta_1(s))^{-2\ell}
\left(1+O(\ell^{-1})\right)\\
&=
C_{\rm el}(s)\ell^{-4}\lambda(\eta_{\rm el}(s))^{-\ell}
\left(1+O(\ell^{-1})\right),
\qquad \eta_{\rm el}(s)=2\eta_1(s)^2-1,\,\,\,\,\,
C_{\rm el}(s)=|C_{f}(s)|^2>0.
\end{align}
 For fixed $s$, we define
\begin{equation}
\eta(s,y)=\eta_0(s)\sqrt{1+\frac{4y}{\sigma^3}},
\qquad
r(s,y)=\frac{\lambda(\eta(s,y))}{\lambda(\eta_{\rm el}(s))},
\end{equation}
 and that allows us to write the large-$\ell$ asymptotic of $F_{\ell,s}(v)$ as
\begin{equation}
F_{\ell,s}(v)
=
\frac{\lambda(\eta(s,y))^{\ell+1/2}}
{\sqrt{2\pi\ell}(\eta(s,y)^2-1)^{1/4}}
\left(1+O(\ell^{-1})\right).
\end{equation}
Combining this with the elastic large-spin behavior above, and including the partial-wave degeneracy $2\ell+1\sim2\ell$, the singular part of the generating function takes the form
\begin{equation}\label{eq:genfunelaticloc}
\mathcal G_{\rm el}(y)
\sim
\int_{\mu}^{\infty}ds\,D_{\rm el}(s,y)
\sum_{\ell\in{\rm even}}
\ell^{-7/2}r(s,y)^\ell,
\end{equation}
where
\begin{equation}
D_{\rm el}(s,y)
=
\frac{2\sigma}{\pi}\,
\Phi(\sigma)\,(2-v)\,C_{\rm el}(s)\,
\frac{\lambda(\eta(s,y))^{1/2}}
{\sqrt{2\pi}\,(\eta(s,y)^2-1)^{1/4}},
\qquad \sigma=s-\frac{\mu}{3},\quad v=\frac{y}{\sigma^3}.
\end{equation}
All factors in $D_{\rm el}(s,y)$, except $2-v$, are positive on the physical integration contour. The spin sum reaches its convergence boundary when $r=1$, or equivalently
\begin{equation}
\eta(s,y_{\rm el}(s))=\eta_{\rm el}(s)\implies y_{\rm el}(s)=\frac{\sigma^3}{4}
\left[
\left(\frac{\eta_{\rm el}(s)}{\eta_0(s)}\right)^2-1
\right].
\end{equation} The first singularity of the energy integral is therefore located at the lower envelope of
the fixed-energy convergence boundaries
\begin{equation}
    y_*=\min_{s\geq4M^2}y_{\rm el}(s).
\end{equation}
Indeed, for $y < y_*$ the spin sum converges uniformly over the full energy contour. At $y = y_*$, uniform
convergence first fails at the minimizing energy $s = s_*$. This is the essential difference from the CFT analysis of Section~\ref{sec:CFT} : in the CFT problem one studies a discrete fixed-twist contribution, whereas in the QFT problem
the partial-wave data are integrated over a continuous energy variable. The QFT singularity is consequently
selected by an additional energy saddle. We can write down $y_{\rm el}$ conveniently in terms of $\eta_1(s)$,
\begin{equation}\label{eq:stationary-polynomial}
    \frac{y_{\rm el}(\eta_1)}{M^6}=\frac{128(\eta_1+2)(2\eta_1+1)(3\eta_1-1)(6\eta_1+5)}{27(\eta_1-1)^2}.
\end{equation}
The physical energy range maps as
\[
s\in(4M^2,\infty)
\quad\Longleftrightarrow\quad
\eta_1\in(\infty,1).
\]
Since this change of variables is one-to-one,
\[
\min_{s>4M^2}y_{\rm el}(s)
=
\min_{\eta_1>1}y_{\rm el}(\eta_1).
\]
The stationary point is given by
\begin{equation}
\label{eq:stationary-quartic}
8\eta_1^4-4\eta_1^3-36\eta_1^2-15\eta_1+3=0.
\end{equation}
and there is only one solution in $\eta_1>1$ domain, $\eta_{1,*}=2.53968160048...$. Moreover, $y_{\rm el}(\eta_1)\to\infty$ both as $\eta_1\to1^+$ and as
$\eta_1\to\infty$, while $y_{\rm el}''(\eta_{1,*})>0$. Since
Eq.~\eqref{eq:stationary-quartic} has a unique solution in the physical
domain $\eta_1>1$, this stationary point is the unique global minimum.
Restoring the mass scale $M$, we obtain
\begin{equation} \label{eq: s-y minimal}
s_*=9.195879458\ldots\,M^2,
\qquad
y_*=7393.203916\ldots\,M^6.
\end{equation}
Following a straightforward calculation, shown in Appendix~\ref{app: saddle}, and combining the spin sum with the energy saddle, we obtain
\begin{equation}
\mathcal G_{\rm el}(y)
=
K_{\rm el}\,\delta^3\log\delta+\cdots,\qquad
\delta=1-\frac{y}{y_*}
\label{eq:Gelasticsing}
\end{equation}
where
\begin{equation}
K_{\rm el}
=
\frac{\sqrt{\pi}}{12}
D_{\rm el}(s_*,y_*)\frac{A_*^3}{\sqrt{B_*}}
=
\frac{\sqrt{\pi}}{12}
D_{\rm el}(s_*,y_*)A_*^{5/2}
\sqrt{\frac{2y_*}{y_{\rm el}''(s_*)}}.
\label{eq:Kelastic}
\end{equation}
All factors in Eq.~\eqref{eq:Kelastic}, except the factor $2-v_*$ contained
in $D_{\rm el}$, are strictly positive. Since Eq.~\eqref{eq: s-y minimal} implies
$v_*>2$, it follows that
\begin{equation}
D_{\rm el}(s_*,y_*)<0,
\qquad
K_{\rm el}<0.
\label{eq:Kelnonzero}
\end{equation}

We conclude that any nontrivial elastic absorptive part with a nonzero
two-particle threshold coefficient produces a definite, nonvanishing first
singularity in the locality generating function. Since $y_{\rm el}(s)$ has a
unique global minimum, the elastic sector contains no second energy saddle at
the same value $y_*$ that could cancel this term. The locality equation must
therefore receive an additional absorptive contribution whose
generating-function singularity occurs at the same $y_*$ and carries the
opposite residue.

\subsection{The compensating locality singularity and particle production}
\label{sec:compensating-singularity}
The family $W_{-1,m}$ fixes the position of the
singularity in the generating variable $y$, but by itself does not determine
the energy at which the compensating contribution is supported. This
information follows from the higher locality families $W_{-r,m}$.

On the physical $s$-channel contour $s_1=\sigma$, so that
\begin{equation}
s_2+s_3=-\sigma,
\qquad
s_2s_3=-\frac{y}{\sigma}=-\sigma^2v,
\end{equation}
and the definitions in Eq.~\eqref{eq: xy definition} give
\begin{equation}
y=\sigma^3v,
\qquad
x=\sigma^2(1+v).
\label{eq:xy-sigma-v}
\end{equation}
These relations hold throughout the dispersive contour and, in particular,
at its convergence boundary.

Repeating the generating-function sum for the family $W_{-r,m}$, one finds
that its singular part differs from that of $W_{-1,m}$ by the factor
\begin{equation}
\left[\sigma^2(1+v)\right]^{r-1}=x^{r-1}.
\label{eq:higher-family-factor}
\end{equation}
Suppose that the isolated saddles contributing at $y=y_*$ are labelled by
$i$, and let $K_i$ denote their singular coefficients in the $W_{-1,m}$
generating function. Locality of the higher families requires
\begin{equation}
\sum_i K_i x_i^{r-1}=0,
\qquad
r=1,2,\ldots.
\label{eq:moment-locality}
\end{equation}
Introducing an auxiliary variable $w$, these equations may be combined,
for sufficiently small $|w|$, into
\begin{equation}
0
=
\sum_{r=1}^{\infty}w^{r-1}
\sum_i K_i x_i^{r-1}
=
\sum_i\frac{K_i}{1-wx_i}.
\label{eq:w-generating-function}
\end{equation}
Grouping together saddles with the same value of $x_i$, we may equivalently
write
\begin{equation}
\sum_X
\frac{\displaystyle\sum_{i:\,x_i=X}K_i}
{1-wX}
=0,
\label{eq:grouped-w-generating-function}
\end{equation}
where $X$ runs over the distinct values taken by the $x_i$. Near
$w=1/X$, only the corresponding term is singular, while all terms with
different values of $X$ remain regular. The coefficient of each pole must
therefore vanish separately:
\begin{equation}
\sum_{i:\,x_i=X}K_i=0
\qquad
\text{for every distinct }X.
\label{eq:fixed-x-cancellation}
\end{equation}
Consequently, the nonzero elastic coefficient $K_{\rm el}$ can only be
cancelled by additional saddles with the same value $x=x_*$. Together with
the $W_{-1,m}$ condition, this implies
\begin{equation}
x_{\rm cr}=x_*,
\qquad
y_{\rm cr}=y_*.
\label{eq:same-xy}
\end{equation}

We now explain the physical meaning of Eq.~\eqref{eq:same-xy}. Since $x$ and
$y$ are symmetric functions of $s_1,s_2,s_3$, they determine the three
shifted Mandelstam variables only up to permutation. More explicitly,
$s_1,s_2,s_3$ are the roots of
\begin{equation}
\xi^3-x\xi+y=0.
\label{eq:crossing-cubic}
\end{equation}
Thus, specifying $(x,y)$ determines the set of three roots, but does not
specify which root is to be called $s_1$, which is to be called $s_2$, and
which is to be called $s_3$. The different assignments are related by
crossing and form the crossing orbit of the point $(x,y)$.

For the elastic saddle, the corresponding unshifted Mandelstam variables
form the set
\begin{equation}
\{s_*,t_*,u_*\},
\qquad
s_*+t_*+u_*=4M^2.
\end{equation}
The original representative is obtained by choosing $s=s_*$. The angular
position of the elastic edge determines
\begin{equation}
t_*
=
\frac{s_*-4M^2}{2}
\left(\eta_{\rm el}(s_*)-1\right).
\end{equation}
Using
\begin{equation}
\eta_{\rm el}(s)=2\eta_1(s)^2-1,
\qquad
\eta_1(s)=\frac{s+4M^2}{s-4M^2},
\end{equation}
we obtain
\begin{equation}
t_*
=
\frac{16M^2s_*}{s_*-4M^2}.
\label{eq:tstar}
\end{equation}
With $s_*$ from \eqref{eq: s-y minimal}, the other two Mandelstam variables of the orbit are
\begin{equation}
t_*=28.31745280\ldots\,M^2,
\qquad
u_*=4M^2-s_*-t_*=-33.51333226\ldots\,M^2.
\label{eq:mandelstam-orbit-numerics}
\end{equation}

There are therefore two representatives of this crossing orbit that have a
physical $s$-channel energy. The first is the original ordering
\begin{equation}
(s,t,u)=(s_*,t_*,u_*),
\end{equation}
for which the physical energy is $s=s_*$. The second is obtained by the
crossing permutation $s\leftrightarrow t$,
\begin{equation}
(s,t,u)=(t_*,s_*,u_*).
\end{equation}
For this ordering, the physical $s$-channel energy is
\begin{equation}
s_{\rm cr}=t_*=\frac{16M^2s_*}{s_*-4M^2},
\label{eq:scr}
\end{equation}
with the value given in \eqref{eq:mandelstam-orbit-numerics}.
The third possible choice gives $s=u_*<0$ and does not lie on the physical
$s$-channel integration contour.
The angular variable at the crossed representative follows directly from
the same permutation. After exchanging $s$ and $t$, the new physical energy
is $s_{\rm cr}=t_*$, while the new value of $t$ is $s_*$. Hence
\begin{equation}
\eta_{\rm cr}(s_{\rm cr})
=
1+\frac{2s_*}{s_{\rm cr}-4M^2}
=
1.7563193\ldots.
\label{eq:etacr-simple}
\end{equation}
As a function of energy, the crossed image of the elastic edge is
\begin{equation}
\eta_{\rm cr}(s)
=
\frac{\eta_1(s)^2-3\eta_1(s)+4}
{5-3\eta_1(s)},
\label{eq:etacr}
\end{equation}
which reproduces \eqref{eq:etacr-simple} at $s=s_{\rm cr}$, where $\eta_1(s_{\rm cr})=1.3289818\ldots$.
It is important that locality is not imposed separately at each energy. The generating function contains an integral over the physical $s$-channel
energy. The elastic singularity is generated by a saddle of this integral at $s=s_*$, while its compensating contribution may arise from another saddle
at $s=s_{\rm cr}$. Locality requires cancellation in the complete energy integral, rather than pointwise cancellation at fixed $s$.

To verify the prediction from locality, we now focus on pure $\lambda\phi^4$ theory. The $\mathbb Z_2$ symmetry forbids the $2\to3$ process, so the first particle-production channel is $2\to4$, with threshold $s_{\rm th}^{2\to4}=16M^2$. The elastic saddle lies below this threshold, $s_*\simeq9.20\,M^2<16M^2$, so the four-particle channel is closed there:
\begin{equation}
\widehat a_\ell^{2\to4}(s_*)=0.
\label{eq:no-production-at-sstar}
\end{equation}
The crossed representative lies above it, $s_{\rm cr}\simeq28.32\,M^2>16M^2$, and there the $2\to4$ channel is open.

There is also a useful sign interpretation. At the original saddle,
\begin{equation}
v_*=\frac{y_*}{\sigma_*^3}
=
15.21048\ldots>2,
\end{equation}
so the factor $2-v_*$ in the locality kernel is negative. Positive
absorptive weight supported at the same direct saddle would therefore
contribute with the same sign as $K_{\rm el}<0$ and could not cancel it.
At the crossed representative, $y=y_*$ is unchanged, but the physical
energy and hence $\sigma$ are different:
\begin{equation}
v_{\rm cr}
=
\frac{y_*}{\sigma_{\rm cr}^3}
=
0.376\ldots<2.
\label{eq:vcr}
\end{equation}
The factor $2-v_{\rm cr}$ is positive, allowing positive inelastic
absorptive weight at the crossed saddle to produce the opposite singular
coefficient. The required contribution cannot be elastic. Equivalently, the elastic edge at this energy lies above the required one,
\begin{equation}
\eta_{\rm el}(s)-\eta_{\rm cr}(s)
=
\frac{
3\left(\eta_1(s)^2-1\right)
\left(3-2\eta_1(s)\right)}
{5-3\eta_1(s)},
\end{equation}
which is positive at $s=s_{\rm cr}$. Numerically,
\begin{equation}
\eta_{\rm el}(s_{\rm cr})=2.5323854\ldots
>
\eta_{\rm cr}(s_{\rm cr})=1.7563193\ldots.
\label{eq:edge-comparison}
\end{equation}
Since $\lambda(\eta)=\eta+\sqrt{\eta^2-1}$ is monotonically increasing for
$\eta>1$, the compensating contribution falls off more slowly at large
spin:
\begin{equation}
\lambda\!\left(\eta_{\rm cr}\right)^{-\ell}
\gg
\lambda\!\left(\eta_{\rm el}\right)^{-\ell},
\qquad
\ell\to\infty.
\label{eq:exponential-comparison}
\end{equation}
It cannot therefore be supplied by the purely elastic square at
$s=s_{\rm cr}$. Locality requires additional absorptive weight on the
compensating edge.

We now identify this additional contribution in $\lambda\phi^4$ theory.
At the first relevant perturbative order, unitarity decomposes the
absorptive part of the elastic amplitude into intermediate-state
contributions. The four-particle contribution is schematically
\begin{equation}
2\,{\rm Im}\,\mathcal M_{2\to2}\big|_4
=
\frac{1}{4!}
\int d\Phi_4\,
\mathcal M_{2\to4}(p_1,p_2;X)
\mathcal M_{2\to4}^{*}(p_3,p_4;X).
\label{eq:four-particle-unitarity}
\end{equation}
Thus $\widehat a_\ell^{2\to4}$ denotes the contribution of the
four-particle intermediate state to the two-to-two absorptive partial
wave.
The four-particle cut develops its nearest crossed-channel singularity at
\begin{equation}
t_1(s)=\frac{4M^2s}{s-16M^2}.
\label{eq:t1-four-particle}
\end{equation}
The corresponding angular edge is
\begin{equation}
\eta_{2\to4}(s)
=
1+\frac{2t_1(s)}{s-4M^2}
=
\frac{\eta_1(s)^2-3\eta_1(s)+4}
{5-3\eta_1(s)}
=
\eta_{\rm cr}(s).
\label{eq:eta-2to4}
\end{equation}
As expected from crossing symmetry of the double spectral function, the four-particle edge coincides with the edge selected by locality \eqref{eq:etacr}. The endpoint behavior of the four-particle phase-space integral gives
\begin{equation}
\widehat a_\ell^{2\to4}(s)
\sim
C_{2\to4}(s)\,\ell^{-4}
\lambda\!\left(\eta_{\rm cr}(s)\right)^{-\ell}.
\label{eq:2to4-large-spin}
\end{equation}
Consequently, at $s=s_{\rm cr}$,
\begin{equation}
\frac{
\widehat a_{\ell+2}^{2\to4}(s_{\rm cr})
}{
\widehat a_{\ell}^{2\to4}(s_{\rm cr})
}
\longrightarrow
\lambda\!\left(\eta_{\rm cr}(s_{\rm cr})\right)^{-2}
=
0.0976469\ldots.
\label{eq:large-spin-ratio}
\end{equation}
By contrast, the elastic square at the same energy is controlled by
$\eta_{\rm el}(s_{\rm cr})>\eta_{\rm cr}(s_{\rm cr})$ and is exponentially
subleading. The large-spin power $\ell^{-4}$ in \eqref{eq:2to4-large-spin} is the same as in the elastic tail. The spin sum and the energy integral around $s_{\rm cr}$ therefore produce a singularity of the same form, $\delta^3\log\delta$, which can cancel \eqref{eq:Gelasticsing}. In the normalization used here, after removing the common positive $O(\lambda^4)$ factor, the singular coefficients are 
\begin{equation}
K_{\rm el}
=
-1.9298483\ldots\times10^{-6},
\qquad
K_{2\to4}
=
+1.9298483\ldots\times10^{-6}.
\label{eq:residue-numerics}
\end{equation}
Hence
\begin{equation}
K_{\rm el}+K_{2\to4}=0.
\label{eq:residue-cancellation}
\end{equation}
The particle-production cut therefore supplies exactly the singularity
required to restore locality at this order.

The logic is more general than the perturbative $\lambda\phi^4$ example. Starting from the elastic sector, the hierarchy of locality constraints fixes the crossing-symmetric point $(x_*,y_*)$ at which additional absorptive support is required, and the allowed energies are the representatives of its crossing orbit on the physical contour. In $\lambda\phi^4$ theory the low-energy representative lies below the first production threshold and the high-energy one lies above it. The location of the four-particle edge, and the exponential large-spin behaviour it implies, can also be obtained from the support of the Mandelstam double spectral function and the Froissart--Gribov formula \cite{Mandelstam:1958xc,Froissart:1961ux,Gribov:1961fr,Correia:2020xtr}. That a nontrivial $S$-matrix in $d>2$ must contain particle production is a classic result \cite{Aks:1965qga}. What is new here is the singular coefficient. The locality generating function predicts that the inelastic contribution must reproduce $-K_{\rm el}$ at the crossed saddle, and the explicit $2\to4$ computation confirms this, $K_{\rm el}+K_{2\to4}=0$. This logic can be iterated order by
order in perturbation theory. In \(\lambda\phi^4\) theory, the
\(2\to 2n\) amplitude first appears at \(O(\lambda^n)\), and its contribution
to the two-to-two absorptive amplitude therefore starts at
\(O(\lambda^{2n})\). After the elastic and lower-multiplicity cuts at this
order have been included, the remaining locality singularity fixes the
crossing orbit and the leading large-spin singular coefficient of the new
\(2n\)-particle cut. Therefore locality recursively determines the
leading edge contribution of the \(2\to 2n\) channels. 

\section{Locality in Conformal Field Theory}\label{sec:CFT}
We consider the following family of locality conditions in CFT \cite{Gopakumar:2021dvg},
\begin{equation}
M_{-1,m}
=
\sum_{\mathcal O}\sum_{k=0}^{\infty}
c_{\Delta,\ell}^{(k)}\,
B_{m-1,m}^{(\Delta,\ell,k)}
=0,
\qquad m\geq 2,
\end{equation}
where the sum runs over the primaries $\mathcal O=(\Delta,\ell)$ in $\phi\times\phi$, with twist $\tau=\Delta-\ell$, and $k$ is the descendant level. With blocks normalised as $G_{\Delta,\ell}\simeq u^{\tau/2}(1-v)^\ell$ and the measure of \eqref{eq:Mellin-def},
\begin{equation}
c_{\Delta,\ell}^{(k)}
=
\frac{a_{\Delta,\ell}\,\mathcal N_k(\Delta,\ell)}{\Gamma^2\!\big(\Delta_\phi-\frac\tau2-k\big)},
\qquad
\mathcal N_k(\Delta,\ell)
=
\frac{2^{\ell}\,\Gamma(\tau+2\ell)\,\Gamma(\tau+2\ell-1)}{\Gamma(\frac\tau2+\ell)^4\,\Gamma(\tau+\ell-1)\,k!\,(\Delta-\frac d2+1)_k},
\label{eq:ck-def}
\end{equation}
where $a_{\Delta,\ell}$ is the squared OPE coefficient. The factor $1/\Gamma^2(\Delta_\phi-\frac\tau2-k)$ vanishes quadratically at the double-twist values $\tau=2\Delta_\phi+2n$. Perturbative data therefore enter only through the moments $\langle a\gamma^j\rangle$ with $j\geq2$, where $\gamma$ is the anomalous dimension measured from $2\Delta_\phi+2n$.

For this family, the kernel simplifies to
\begin{equation}
B_{m-1,m}^{(\Delta,\ell,k)}
=
\tau_k^{-(3m-1)}
\left[
-\frac{4^{m-1}}{(m-1)!}
\partial_\xi^{m-1}F_{\ell,k}(\xi)
+
2\frac{4^m}{m!}
\partial_\xi^mF_{\ell,k}(\xi)
\right]_{\xi=1},
\end{equation}
where
\begin{equation}
\tau_k
=
\frac{\tau}{2}
+k-\frac{2\Delta_\phi}{3},\qquad F_{\ell,k}(\xi)
=
Q^{(k)}_{\ell,\tau}\!\left(
\frac{\tau_k}{2}(\sqrt{\xi}-1)
\right),
\end{equation}
and $Q^{(k)}_{\ell,\tau}(s)$ is the Mack polynomial \eqref{eq:exact-mack}.

Although the kernel involves derivatives whose order grows with $m$,
these derivatives can be conveniently resummed. We define
\begin{equation}
h_j^{(\ell,k)}
\equiv
\frac{4^j}{j!}
\left.
\partial_\xi^jF_{\ell,k}(\xi)
\right|_{\xi=1}.
\end{equation}
It follows that
\begin{equation}
F_{\ell,k}(1+4z)
=
\sum_{j=0}^{\infty}
h_j^{(\ell,k)}z^j,
\end{equation}
and therefore
\begin{equation}
B_{m-1,m}^{(\Delta,\ell,k)}
=
\tau_k^{-(3m-1)}
\left(
-h_{m-1}^{(\ell,k)}
+2h_m^{(\ell,k)}
\right).
\end{equation}

We now introduce the generating function
\begin{equation}
\mathcal M(y)
=
\sum_{m=2}^{\infty}y^m M_{-1,m}.
\end{equation}
For fixed $(\Delta,\ell,k)$, introducing $z=\frac{y}{\tau_k^3}$ we get
\begin{equation}
\begin{aligned}
\sum_{m=2}^{\infty}
y^m B_{m-1,m}^{(\Delta,\ell,k)}
&=
\tau_k
\sum_{m=2}^{\infty}
z^m
\left(
-h_{m-1}^{(\ell,k)}
+2h_m^{(\ell,k)}
\right)
\\
&=
\tau_k
\left[
(2-z)F_{\ell,k}(1+4z)
-(2-z)F_{\ell,k}(1)
-2z h_1^{(\ell,k)}
\right].
\end{aligned}
\end{equation}
Using $h_1^{(\ell,k)}=4F'_{\ell,k}(1)$, we obtain
\begin{equation} \label{eq:generating function}
\boxed{
\sum_{m=2}^{\infty}
y^m B_{m-1,m}^{(\Delta,\ell,k)}
=
\tau_k
\left[
(2-z)
\left(
F_{\ell,k}(1+4z)-F_{\ell,k}(1)
\right)
-8zF'_{\ell,k}(1)
\right].
}
\end{equation}

Thus the sequence of increasingly high derivatives appearing in
$M_{-1,m}$ is resummed into the full Mack polynomial evaluated at
$1+4z$, together with terms polynomial in $z$ arising from the
omission of the $m=0,1$ terms. The point at which the Mack polynomial is evaluated has a simple meaning. On the pole $s_1=\tau_k$ the crossing-symmetric variable is $y=-s_1s_2s_3=\tau_k\,s_2(\tau_k+s_2)$. Solving for $s_2$ gives $s_2=\frac{\tau_k}{2}(\sqrt{1+4z}-1)$, which is exactly the argument of $Q^{(k)}_{\ell,\tau}$ in $F_{\ell,k}(1+4z)$. The generating function is therefore a sum over the spectrum of the locality kernel $\tau_k(2-z)$ times the Mack polynomial at the value of $s_2$ fixed by $y$.
\paragraph{Origin of the singularities.} For fixed $(\Delta,\ell,k)$ every term of the generating function is regular in $y$. Singularities can only come from the sum over spin. At large spin and fixed $s_2$, the normalised Mack polynomial grows as
\begin{equation}
\mathcal N_k\,Q^{(k)}_{\ell,\tau}(s_2)\simeq4^{\ell}\,\ell^{\,2s_2-\frac{2\Delta_\phi}{3}+\frac12}\big(1+O(\ell^{-1})\big),
\end{equation}
while the ope data of a twist family decay as $4^{-\ell}\ell^{\beta}\sum_j c_j\ell^{-j}$, possibly with powers of $\log\ell$. Each term of the product therefore behaves as $\ell^{X-1}\log^m\ell$, with $X$ linear in $s_2(y)$, and
\begin{equation}
\sum_{\ell\ \rm even}\ell^{X-1}\log^m\ell=\frac{(-1)^{m+1}\,m!}{2\,X^{m+1}}+\text{regular}.
\label{eq:spin-sum-pole}
\end{equation}
Every term of the large-spin expansion thus produces a pole in $y$, located where $X=0$. Higher-order poles arise from $\log\ell$ terms in the data, and, in perturbation theory, from the dependence of $X$ on $\epsilon$. Since $y=\tau_k s_2(\tau_k+s_2)$ is symmetric under $\tau_k\leftrightarrow s_2$, a pole of one family at $(\tau_k,s_2)=(A,B)$ coincides with a pole of another family at $(B,A)$. The descendant level of one family is exchanged with the large-spin order of the other. On the diagonal $s_2=\tau_k$ one has $z=2$, and the kernel removes the pole. Locality requires the total singular part to vanish at every such point.
\subsection{Twist-four data from the $M_{-1,m}$ Locality equations at $O(\epsilon^4)$} \label{subsection:$e^4$ WF analysis}

We now examine the consequences of the $M_{-1,m}$ locality equations for the Wilson--Fisher fixed point at $O(\epsilon^4)$. At this order the locality constraints
receive contributions only from the twist-two and twist-four sectors,
\begin{equation}
M_{-1,m}^{(2)}+M_{-1,m}^{(4)}=0.
\end{equation}
We now fix the perturbative notation used throughout this section. For the
leading twist-two operators \(j_\ell\), we write
\begin{align}
\Delta_{2,\ell}
&=
2\Delta_\phi+\ell+\gamma_{2,\ell},
&
\gamma_{2,\ell}
&=
\gamma_{22,\ell}\epsilon^2
+\gamma_{23,\ell}\epsilon^3
+\gamma_{24,\ell}\epsilon^4+\cdots,
\nonumber\\
C_{\phi\phi j_\ell}^2
&=
a_{20,\ell}
+a_{21,\ell}\epsilon
+a_{22,\ell}\epsilon^2+\cdots .
\label{eq:twist-two-notation}
\end{align}
For the twist-four operators, we use
\begin{align}
\Delta_{4,\ell}
&=
2\Delta_\phi+2+\ell+\gamma_{4,\ell},
&
\gamma_{4,\ell}
&=
\gamma_{41,\ell}\epsilon
+\gamma_{42,\ell}\epsilon^2
+\gamma_{43,\ell}\epsilon^3+\cdots,
\nonumber\\
C_{\phi\phi{\cal O}_{4,\ell}}^2
&=
\epsilon^2
\left(
a_{40,\ell}
+a_{41,\ell}\epsilon
+a_{42,\ell}\epsilon^2+\cdots
\right).
\label{eq:twist-four-notation}
\end{align}
We suppress the spin label on \(a_{ij,\ell}\) and \(\gamma_{ij,\ell}\)
whenever no confusion can arise. For the twist-four sector, brackets denote
the sum over operators which are degenerate at the free point.
We parameterize the unknown twist-four averaged data as
\begin{equation}
A_{4,\ell}
\equiv
\left.
\left\langle
C_{\phi\phi{\cal O}}^2\gamma_{\cal O}^2
\right\rangle_{\tau=4,\ell}
\right|_{\epsilon^4}
=
C\,4^{-\ell}\ell^\alpha
\left(
1+\frac{b_1}{\ell}
+\frac{b_2}{\ell^2}
+\frac{b_3}{\ell^3}
+\cdots
\right).
\end{equation}
We also work in \(d=4-\epsilon\), with
\begin{equation}
\Delta_\phi
=
1-\frac{\epsilon}{2}
+\frac{\epsilon^2}{108}
+\frac{109\epsilon^3}{11664}
+O(\epsilon^4).
\label{eq:Delta-phi-WF}
\end{equation}
For the twist-two sector, the first large spin branch at descendant level
$k$ has the form
\begin{equation}
{\cal I}_{\ell,k}^{(2,+)}
=
\ell^{\sigma_k^{(2)}-3}
\sum_{j=0}^{\infty}
\frac{V_{k,j}\!\left(\sigma_k^{(2)}\right)}{\ell^j},
\end{equation}
where
\begin{equation}
\sigma_k^{(2)}(y)
=
\left(k+\frac13\right)
\left[
\sqrt{
1+\frac{4y}{(k+\frac13)^3}
}
-1
\right]
-\frac23 .
\end{equation}
In terms of the variable $s_2$ of the previous section, $\sigma_k^{(2)}=2s_2-\frac23$.
By \eqref{eq:spin-sum-pole}, the $j$-th inverse-spin term produces a pole when
$\sigma_k^{(2)}=j+2$, corresponding to
\begin{equation}
y_{k,j}^{(2)}
=
\frac{
(3k+1)(3j+8)(6k+3j+10)
}{108}.
\end{equation}

Similarly, for the twist-four sector at descendant level $k$,
\begin{equation}
\sigma_k^{(4)}(y)
=
\left(k+\frac43\right)
\left[
\sqrt{
1+\frac{4y}{(k+\frac43)^3}
}
-1
\right]
-\frac23,
\end{equation}
and the $r$-th inverse-spin term gives
\begin{equation}
y_{k,r}^{(4)}
=
\frac{
(3k+4)(3r+2)(6k+3r+10)
}{108}.
\end{equation}

The nearest singularity occurs at $y=20/27$, where the leading
$k=0$ twist-two contribution and the leading $k=0$ twist-four contribution
coincide. Matching the large spin powers fixes $\alpha=-3/2$, while
matching the residues gives $C=\sqrt{\pi}/162$. Hence
\begin{equation}
A_{4,\ell}
\sim
\frac{\sqrt{\pi}}{162}\,
4^{-\ell}\ell^{-3/2}.
\end{equation}

We next consider the subleading singularities of the $k=0$ twist-four
sector. They occur at
\begin{equation}
y_n
=
\frac{9(n+2)^2-16}{27},
\qquad
z_n
=
\frac{y_n}{(4/3)^3}
=
\frac{9(n+2)^2-16}{64}.
\end{equation}
The exact locality kernel contributes the factor
\begin{equation}
2-z_n
=
\frac{9(2-n)(n+6)}{64}.
\end{equation}
This is nonzero for all $n\geq0$ except $n=2$.

At the first subleading singularity, $y_1=65/27$, there is no other
colliding sector. The twist-four residue must therefore vanish by itself,
which gives $b_1=-19/8$.

At the next singularity, $y_2=128/27$, one has $z_2=2$. The corresponding
pole is therefore removed by the exact zero of the locality kernel, and
$b_2$ is not determined by this family of constraints.

The next nontrivial equation occurs at $y_3=209/27$. The $k=0$
twist-four residue is proportional to
\begin{equation}
D_3(3)
=
b_3+\frac{43}{8}b_2-\frac{8493}{512}.
\end{equation}
There is a nominal twist-two collision at the same point, corresponding
to $(k,j)=(1,1)$, but its residue vanishes. Hence
\begin{equation}
b_3
=
-\frac{43}{8}b_2+\frac{8493}{512}.
\end{equation}

This vanishing is part of a general property of the twist-two large-spin
expansion. Introducing
\begin{equation}
N=\ell+\frac12,
\end{equation}
the first branch can be organized as
\begin{equation}
{\cal I}_{\ell,k}^{(2,+)}
=
{\cal N}_k(\sigma)\,
N^{\sigma-3}
\left[
1+\frac{c_{k,1}(\sigma)}{N^2}
+\frac{c_{k,2}(\sigma)}{N^4}
+\cdots
\right].
\end{equation}
Only even inverse powers of $N$ appear. Re-expanding in $1/\ell$, the
coefficient of $\ell^{-j}$ is
\begin{equation}
V_{k,j}(\sigma)
=
\sum_{r=0}^{\lfloor j/2\rfloor}
c_{k,r}(\sigma)\,
2^{-(j-2r)}
\binom{\sigma-3-2r}{j-2r},
\qquad
c_{k,0}=1.
\end{equation}
At the nominal pole $\sigma=j+2$,
\begin{equation}
V_{k,j}(j+2)
=
\sum_{r=0}^{\lfloor j/2\rfloor}
c_{k,r}(j+2)\,
2^{-(j-2r)}
\binom{j-1-2r}{j-2r}.
\end{equation}
For $j=2s+1$, every binomial coefficient is of the form
$\binom{q}{q+1}$, and therefore
\begin{equation}
V_{k,2s+1}(2s+3)=0.
\end{equation}
Thus all odd inverse-spin poles of the twist-two sector have zero residue.

For even $j=2s$, the term with $r=s$ survives. The corresponding pole
positions moreover satisfy the identity
\begin{equation}
y_{k,2s}^{(2)}
=
y_{s,2k}^{(4)}.
\end{equation}
Hence every non-vanishing twist-two pole coincides with a twist-four
descendant pole. The locality equations therefore form a triangular
hierarchy: at the $n$-th $k=0$ twist-four singularity, $b_n$ is determined
in terms of lower-order twist-four coefficients and the known twist-two
source, with the single exception of $n=2$.

It is useful to examine the next two equations explicitly. At
$y_4=308/27$ there are four non-vanishing sectors at the same
exponential scale: the twist-four contributions $(k,r)=(0,4),(1,2)$
and the twist-two contributions $(k,j)=(1,2),(2,0)$. Including the
relative kernel and Jacobian factors, cancellation of the complete
residue gives
\begin{equation}
b_4
=
\frac{2441}{128}b_2
-\frac{2433735}{32768}.
\end{equation}
The next singularity provides a particularly simple check. At
$y_5=425/27$ the only twist-four pole is $(k,r)=(0,5)$. There is a
nominal twist-two collision $(k,j)=(1,3)$, but its residue vanishes
because $j$ is odd. The twist-four residue must therefore vanish by
itself. Expanding the $k=0$ block to the required order gives
\begin{equation}
D_5(5)
=
b_5+\frac{67}{8}b_4+\frac{5833}{128}b_3
+\frac{145081}{1024}b_2
+\frac{8726491}{32768}b_1
+\frac{68030077}{262144},
\end{equation}
and hence
\begin{equation}
b_5
=
-\frac{57809}{1024}b_2
+\frac{62674821}{262144}.
\end{equation}

These results reveal a considerable simplification of the locality
recursion. Introduce a new set of coefficients $r_n$ by the formal
large-spin reorganization
\begin{equation}
1+\sum_{n=1}^{\infty}\frac{b_n}{\ell^n}
=
\ell^{1/2}
\frac{\Gamma(\ell+1)}{\Gamma(\ell+\frac32)}
\sum_{n=0}^{\infty}\frac{r_n}{\ell^n}.
\end{equation}
This is only a change of variables in the asymptotic expansion. Using
$\ell^{1/2}\Gamma(\ell+1)/\Gamma(\ell+\frac32)
=1-3/(8\ell)+25/(128\ell^2)+\cdots$, the locality results obtained
above translate into
\begin{equation}
\begin{aligned}
&r_0=1,
\qquad
r_1=-2,
\qquad
r_2=b_2-\frac{121}{128},
\\
&r_3=-5b_2+\frac{2141}{128},
\qquad
r_4=17b_2-\frac{8713}{128},
\qquad
r_5=-49b_2+\frac{26921}{128}.
\end{aligned}
\end{equation}
Remarkably, the independently derived locality equations at
$n=3,4,5$ are equivalent to
\begin{equation}
r_n+5r_{n-1}+8r_{n-2}+4r_{n-3}=0.
\label{eq:r-recursion}
\end{equation}
We therefore conjecture that Eq.~\eqref{eq:r-recursion} is the
all-order form of the $M_{-1,m}$ pole-cancellation hierarchy for
$n\geq3$. Notice that the starting point $n=3$ is consistent with the
special role of $n=2$: the latter is precisely the singularity
annihilated by the zero $z_2=2$ of the locality kernel, and consequently
$r_2$, or equivalently $b_2$, remains free.

Assuming the all-order recurrence \eqref{eq:r-recursion}, its
resummation is immediate. Define
\begin{equation}
R(x)=\sum_{n=0}^{\infty}r_n x^n.
\end{equation}
Multiplying Eq.~\eqref{eq:r-recursion} by $x^n$ and summing over
$n\geq3$ gives
\begin{equation}
\left(1+5x+8x^2+4x^3\right)R(x)
=
1+3x+
\left(b_2-\frac{377}{128}\right)x^2.
\end{equation}
Since
$1+5x+8x^2+4x^3=(1+x)(1+2x)^2$, it is convenient to introduce
$q=b_2-377/128$. We then obtain
\begin{equation}
R(x)
=
\frac{1+3x+q x^2}
{(1+x)(1+2x)^2}.
\end{equation}
Evaluating the formal generating function at $x=1/\ell$ and restoring
the prefactor used in the definition of $r_n$ resums the complete
inverse-spin expansion to
\begin{equation}
A_{4,\ell}(q)
\sim
\frac{\sqrt{\pi}}{162}\,
4^{-\ell}
\frac{\Gamma(\ell+1)}{\Gamma(\ell+\frac32)}
\frac{\ell(\ell+3)+q}
{(\ell+1)(\ell+2)^2}.
\label{eq:A4-resummed}
\end{equation}
Here Eq.~\eqref{eq:A4-resummed} should first be understood as a
resummation of the all order large spin series. In particular, its
expansion reproduces
$b_1=-19/8$, leaves $b_2=q+377/128$ arbitrary, and gives
\begin{equation}
b_3
=
-\frac{43}{8}b_2+\frac{8493}{512},
\qquad
b_4
=
\frac{2441}{128}b_2-\frac{2433735}{32768},
\end{equation}
as obtained independently from the pole cancellation equations.

The $M_{-1,m}$ hierarchy therefore determines the complete
large spin expansion of the twist-four data up to the single
parameter left undetermined by the kernel zero at $n=2$. To fix this
remaining parameter one additional finite-spin datum is required.
Using $A_{4,2}=1/7290$ \cite{Henriksson:2023cnh}, the resummed expression gives
$A_{4,2}(q)=(q+10)/116640$, and hence $q=6$. With this value,
\begin{equation}
A_{4,\ell}
=
\frac{\sqrt{\pi}}{162}\,
4^{-\ell}
\frac{
\left[\ell(\ell+3)+6\right]\Gamma(\ell+1)
}{
(\ell+1)(\ell+2)^2
\Gamma(\ell+\frac32)
}.
\end{equation}

\subsection{Twist-4 data at $O(\epsilon^5)$} \label{sec:5loopdata}
Again our starting point is the $y$ dependent piece in the generating function \eqref{eq:generating function},
\begin{equation}
M_{\ell,k}(y)=\tau_k
\left[
(2-\frac{y}{\tau_k^3})
\left(
F_{\ell,k}(1+4 \frac{y}{\tau_k^3})\right)\right].
\end{equation}
We want to expand this equation to get the $O(\epsilon^5)$ equation. We will again study the large spin sums that gives rise to pole in $y$. The twist-2 contribution of the OPE times the normalization at order $\epsilon^5$ takes the following form,
\begin{equation}
\begin{split}
&\frac{2^{\ell-2}\,a_{20}\,(1+2\ell)\,\gamma_{22}^{2}\,\epsilon^{4}\,k!\,\Gamma(1+2\ell)^{2}}
     {\Gamma(1+\ell)^{4}\,\Gamma(1+k+\ell)}
+\frac{2^{\ell-3}\,\gamma_{22}\,\epsilon^{5}\,k!\,\Gamma(1+2\ell)^{2}}
      {\Gamma(1+\ell)^{4}\,\Gamma(1+k+\ell)}
\Big[\,2a_{21}(1+2\ell)\gamma_{22}\\
&+a_{20}\big((-2+\gamma_E(3+6\ell))\gamma_{22}+4\gamma_{23}+8\ell\,\gamma_{23}\big)
+a_{20}(1+2\ell)\gamma_{22}\big(-4H_{2\ell}+H_{k+\ell}+5\,\psi(1+\ell)\big)\Big].
\end{split}
\end{equation} 
The previous equation further is multiplied to the expanded equation of the non trivial piece of generating equation and re-expanded to $O(\epsilon^5)$,
\begin{equation}
    M_{\ell,k}(y)=M^0_{\ell,k}(y)+\epsilon\, M^1_{\ell,k}(y),
\end{equation}
where 
\begin{equation}
    M^1_{\ell,k}(y)=-\frac{1}{2}\partial_{\Delta_\phi}M_{\ell,k}(y)-\partial_{d}M_{\ell,k}(y)- \partial_{\Delta}M_{\ell,k}(y)
\end{equation}
We have to also expand the ope coefficients and let us introduce few averaged moments for twist-4 operators to simplify the equations, 
\begin{equation}
A_\ell=\left\langle a_{40}\gamma_{41}^2\right\rangle,\qquad
B_\ell=\left\langle a_{41}\gamma_{41}^2\right\rangle,\qquad
C_\ell=\left\langle a_{40}\gamma_{41}^3\right\rangle,\qquad
D_\ell=\left\langle a_{40}\gamma_{41}\gamma_{42}\right\rangle.
\end{equation}
The twist-4 contribution at order $\epsilon^5$ is,
\begin{align}
& \mathcal P_k(\ell)\bigg\{2\epsilon^{4}(3+2\ell)\,M^0_{\ell,k}(y)\,A_\ell
+\epsilon^{5}\Big[(3+2\ell)\Big(\big(-2\partial_{\Delta}M_{\ell,k}(y)-2\,\partial_d M_{\ell,k}(y)-\partial_{\Delta_\phi}M_{\ell,k}(y)\big)A_\ell+2\,\partial_\Delta M_{\ell,k}(y)\,C_\ell\Big)\nonumber
\\
&+M^0_{\ell,k}(y)\Big(2(3+2\ell)B_\ell+4(3+2\ell)D_\ell-\frac{A_\ell}{2+\ell}+2C_\ell\nonumber
\\
&+(3+2\ell)\big[2C_\ell\,\psi(2+k)+(5A_\ell-4C_\ell)\,\psi(2+\ell)+(A_\ell-2C_\ell)\,\psi(3+k+\ell)+4(C_\ell-A_\ell)\,\psi(3+2\ell)\big]\Big)\Big]\bigg\},
\end{align}
where,
\begin{equation}
    \mathcal P_k(\ell)\equiv\frac{2^{5\ell+1}\,(1+k)\,\Gamma(2+k)\,\Gamma\!\big(\tfrac32+\ell\big)^{2}}{\pi\,\Gamma(2+\ell)^{2}\,\Gamma(3+k+\ell)},
\end{equation}
Now the poles will be genrated at exactly the same places as we saw at $O(\epsilon^4)$. But now we can have higher order poles instead of a simple pole. Also note we have computed $A_\ell$ in the previous section. We also take expression of $C_\ell$ from \cite{Henriksson:2023cnh} instead of treating this as an unknown as well. The unknown data, $E_\ell=B_\ell+2D_\ell$, at $O(\epsilon^5)$ has the following large spin expansion,
\begin{equation}
    E_\ell=4^{-\ell}\ell^{-3/2}\sum_{r=0}^{\infty}\frac{c_r+d_r \log(\ell)}{\ell^r}.
\end{equation}
The leading power is dictated by locality, as at $O(\epsilon^4)$. The $\log\ell$ terms are also required: they first appear at order $\ell^{-2}$, where they cancel the double pole at $y=128/27$. Let us look at them explicitly at first few pole locations. At $y=\frac{20}{27}$, the twist 4 contributes the following,
\begin{equation}
\frac{-\frac{3 c_0}{\sqrt{\pi }}+\frac{(6 \gamma_E -5) d_0}{2 \sqrt{\pi }}+\frac{1}{486} (9 \gamma_E -2+\log (4096))}{y -\frac{20}{27}}+\frac{\frac{4 d_0}{\sqrt{\pi }}+\frac{7}{486}}{\left(y -\frac{20}{27}\right)^2}
\end{equation}
The twist-2 sector contributes the following,
\begin{equation}
    -\frac{(7+27 \gamma_E ) }{1458 \left(y -\frac{20}{27}\right)}-\frac{7 }{486 \left(y -\frac{20}{27}\right)^2}.
\end{equation}
Adding these two contributions and solving for $c_0$ and $d_0$ we find,
\begin{align}
   & c_0=\frac{\sqrt{\pi } (36 \log (2)-13)}{4374} ,~~\,\,\,\,\,\,\,\, d_0=0.
\end{align}
Similarly, the pole at $y=65/27$, where the twist-four term of order $\ell^{-1}$ is isolated, gives
\begin{equation}
    c_1= \frac{\sqrt{\pi } (463-684 \log (2))}{34992},~~\,\,\,\,\,\,\,\, d_1= 0.
\end{equation}

Now the next pole is found at $y=128/27$ and this one is interesting. Because the pole gets cancelled by a zero at the same location due to the factor $(2-z)$ in \eqref{eq:generating function}. So only the data arising from double pole gets constrained leaving one free parameter. The twist-2 contributes to this pole,
\begin{equation}
 -\frac{1}{243 (y-\frac{128}{27})}
\end{equation}
and twist-4 gives us,
\begin{equation}
\frac{1}{y-\frac{128}{27}}\bigg[\frac{1}{243} (-9-8 \log (2))-\frac{d_2}{\sqrt{\pi }}\bigg].
\end{equation}
This equation fix $d_2$ leaving $c_2$ free,
\begin{equation}
    d_2=\frac{1}{243} (-2) \sqrt{\pi } (5+\log (16)).
\end{equation}

Locality determines $E_\ell$ only through its large-spin expansion. Solving the pole-cancellation conditions at all collision points up to $y_*=5609/27$ gives the coefficients of $4^{-\ell}\ell^{-3/2}\sum_n (c_n+d_n\log\ell)\,\ell^{-n}$ exactly, up to $n=23$. Here $q$ is kept as a parameter: it is the free constant of the $O(\epsilon^4)$ solution, $A_\ell=\frac{N_\ell}{(\ell+1)(\ell+2)^2}(\ell^2+3\ell+q)$, set to $q=6$ by the one-loop data, and $E_\ell$ depends on it linearly. Now we divide out the same tree-level factor $N_\ell/((\ell+1)(\ell+2)^2)$ that appears in $A_\ell$ and $C_\ell$. Its own $1/\ell$ expansion has rational coefficients, so this step does not mix transcendental numbers. The remaining coefficients are then simple rationals. After that at every order the coefficient is a rational combination of just six transcendental monomials,
\begin{equation}
\ell^{-n}:\qquad g^{(n)}_1+g^{(n)}_2\,q+g^{(n)}_3\,\gamma_E+g^{(n)}_4\log2+g^{(n)}_5\log\ell+g^{(n)}_6\,\log2\,\log\ell,\qquad g^{(n)}_i\in\mathbb Q .
\label{eq:transbasis}
\end{equation}
Moreover, they come in fixed combinations: $\gamma_E$ only as $\log\ell+\gamma_E$, and $\log2$ only as $\log2\ell+\gamma_E$. These are the large-spin signatures of the harmonic sums $S_1(\ell+1)$ and $S_1(2\ell+2)$. This points to an answer built from the same functions that appear in the one-loop data, namely harmonic sums of argument $\ell+1$ and $2\ell+2$ times rational functions of $\ell$.
 
We therefore made the ansatz
\begin{align}
\frac{(\ell+1)(\ell+2)^2}{N_\ell}\,E_\ell={}&q\,X_\ell+\alpha_1\,S_1(\ell+1)X_\ell+(\alpha_2\ell^2+\alpha_3\ell+\alpha_4)\,Y_\ell+\alpha_5\,S_1(\ell+1)+\alpha_6\,S_2(\ell+1)\nonumber\\
&+\alpha_7\ell^2+\alpha_8\ell+\alpha_9\,r_\ell+\kappa,\label{eq:ansatz}
\end{align}
with $Y_\ell=S_1(2\ell+2)-S_1(\ell+1)$, $r_\ell=\frac{2\ell+3}{(\ell+1)(\ell+2)}$ and $X_\ell=r_\ell+Y_\ell$. The coefficients $\alpha_j$ are unknown rationals. The constant $\kappa$ is allowed one free coefficient for each product of transcendentals that can arise ($1,\gamma_E,\log2,q,\gamma_E\log2,q\log2$), since the series was solved with a particular choice of the homogeneous solution. This gives 15 unknowns in total. We expand every function in \eqref{eq:ansatz} at large $\ell$ and match it to the data monomial by monomial in \eqref{eq:transbasis}. The orders $n\le5$ give 24 linear equations, which fix all 15 unknowns:
\[
\alpha_1=-\tfrac{16}{3},\quad (\alpha_2,\alpha_3,\alpha_4)=\big(\tfrac43,4,-\tfrac23\big),\quad \alpha_5=-\tfrac{20}{3},\quad \alpha_6=-\tfrac83,\quad (\alpha_7,\alpha_8)=\big(-\tfrac{13}{27},-\tfrac19\big),\quad \alpha_9=-\tfrac{10}{3}.
\]
The remaining orders $6\le n\le23$ supply 72 further conditions, all of which are satisfied exactly. As an independent check, the closed form also satisfies the locality equations at the twist-four points of orders $\ell^{-24},\dots,\ell^{-30}$ ($y_*$ up to $9200/27$), which played no role in its determination. The final resummed answer takes the following form,
\begin{align}
E_\ell&=\frac{N_\ell}{(\ell+1)(\ell+2)^2}\bigg\{\Big[q-\tfrac{16}{3}S_1(\ell+1)\Big]X_\ell
+\tfrac23(2\ell^2+6\ell-1)\big[S_1(2\ell+2)-S_1(\ell+1)\big]\nonumber\\
&\hspace{3.2cm}-\tfrac{20}{3}S_1(\ell+1)-\tfrac83 S_2(\ell+1)-\frac{13\ell^2+3\ell}{27}-\frac{10}{3}\frac{2\ell+3}{(\ell+1)(\ell+2)}+\kappa\bigg\},\label{eq:Eclosed}\\
X_\ell&=\frac{2\ell+3}{(\ell+1)(\ell+2)}+S_1(2\ell+2)-S_1(\ell+1),\qquad q=6 .
\end{align}
 
 As at $O(\epsilon^4)$, the zero $z=2$ of the locality kernel at $y_2=128/27$ removes one equation. The free constant $\kappa$ multiplies the same homogeneous structure $N_\ell/((\ell+1)(\ell+2)^2)$ as $q$ in \eqref{eq:A4-resummed}. Its value can only come from one finite-spin $O(\epsilon^5)$ datum:
\begin{equation}
E_2=\frac{\kappa-\frac{50}{3}}{116640},\qquad E_0=\frac{\kappa-\frac{40}{3}}{324}.
\end{equation}
The spin-zero twist-four operator $\phi^4$ is non-degenerate, with $\gamma_{41}=1$ and $\gamma_{42}=-\tfrac{35}{54}$ \cite{Henriksson:2022rnm}. Its OPE coefficient to $O(\epsilon^3)$ follows from the dispersive sum rules of \cite{Carmi:2020ekr}, $c^2_{\phi\phi\phi^4}=\frac{\epsilon^2}{54}\big(1-\frac{47}{27}\epsilon\big)+O(\epsilon^4)$. Hence $E_0=-\tfrac{41}{729}$ and
\begin{equation}
\kappa=-\frac{44}{9}.
\end{equation}
With this value \eqref{eq:Eclosed} determines $E_\ell$ at all spins. The spin-two operator is also non-degenerate, and combining $E_2=-\tfrac{97}{524880}$ with the numerical $O(\epsilon^3)$ OPE coefficient of \cite{Carmi:2020ekr} predicts its two-loop anomalous dimension, $\gamma_{42}(\ell=2)=-0.07716(2)$.
\subsection{Comment on $O(\epsilon^6)$ and beyond}
We can now move to higher order in $\epsilon$ expansion following the same procedure. As we can guess that there will be new higher order poles in $y$ that we must cancel as we go to higher order in perturbation theory. First consider the towers of twist $\tau=2\Delta_\phi+2n$ with $n\geq2$, i.e.\ twist six and higher. Their squared OPE coefficients start at $O(\epsilon^4)$, two orders later than those of twist four. Since they enter the locality equations only through $\langle a\gamma^2\rangle$ with $\gamma=O(\epsilon)$, they can first appear at $O(\epsilon^6)$. Here the extra suppression by $\epsilon^2$ is coming from the normalization. We now show that the locality equations require twist-six and higher operators from $O(\epsilon^6)$ onward. The twist 2 data needed for this computation are the ope coefficients $(a_{20}+a_{21}\epsilon+a_{22}\epsilon^2)$ and the anomalous dimension $\gamma_{22}\epsilon^2+\gamma_{23}\epsilon^3+\gamma_{24}\epsilon^4$ which are available from solving the Polyakov conditions. The new twist-4 moments that appear at this order are the following:
\begin{align}
   & F_\ell=\langle a_{42}\gamma_{41}^2\rangle +2\langle a_{41}\gamma_{41}\gamma_{42} \rangle+\langle a_{40}(\gamma_{42}^2+2\gamma_{41}\gamma_{43}) \rangle,\\ \nonumber
 & G_\ell=\langle a_{41}\gamma^3_{41} \rangle+3\langle a_{40} \gamma_{41}^2\gamma_{42} \rangle,\,\,\,\,\,\,
 H_{\ell}=\langle a_{40}\gamma_{41}^4 \rangle.
\end{align}
Now we choose a democratic ansatz for its leading large spin expansion\footnote{If we leave it free it gets fixed by locality conditions.},
\begin{equation}
\big(F_\ell,\,G_\ell,\,H_\ell\big)\simeq\frac{\sqrt\pi}{162}\,4^{-\ell}\ell^{-3/2}\sum_{m=0}^{2}\big(f_m,\,g_m,\,h_m\big)\log^m\ell .
\end{equation}
Now we look at 3 poles where only these unknown leading coefficients of twist-4 data enter into the calculation. For twist-2 we take all the corrections those contribute to these poles. But we don't introduce any other tower of operators. At each point the known terms leave a constant $K$ that the unknowns must cancel. It is the sum of a twist-two and a twist-four part (poles of 4th and 5th order receive no known contribution):
\begin{center}
\begin{tabular}{llcccc|c}
\toprule
$y_*$ & pole order & twist two & $A_\ell$ & $E_\ell$ & $C_\ell$ & $K$\\
\midrule
$\frac{20}{27}$ & 3rd & $0.01120256$ & $-0.00691587$ & $0$ & $-0.00377229$ & $0.00051440$\\
 & 2nd & $0.01905912$ & $-0.01055661$ & $0.00501015$ & $-0.01087948$ & $0.00263318$\\
 & 1st & $-0.03587070$ & $-0.00078435$ & $0.00563256$ & $-0.00481464$ & $-0.03583713$\\
\midrule
$\frac{56}{27}$ & 3rd & $0.41195130$ & $-0.28978052$ & $0$ & $-0.11145405$ & $0.01071673$\\
 & 2nd & $0.17543425$ & $-0.10888052$ & $0.08881623$ & $-0.13617268$ & $0.01919728$\\
 & 1st & $-0.28186702$ & $0.01400298$ & $0.02277293$ & $-0.01139042$ & $-0.25648153$\\
\midrule
$\frac{110}{27}$ & 3rd & $4.27777778$ & $-3.24060738$ & $0$ & $-0.96528730$ & $0.07188310$\\
 & 2nd & $0.57894749$ & $-0.39026177$ & $0.54944606$ & $-0.71176380$ & $0.02636798$\\
 & 1st & $-0.94393252$ & $0.07030328$ & $0.03764790$ & $-0.00123319$ & $-0.83721453$\\
\bottomrule
\end{tabular}
\end{center}
Entries are rounded to eight decimals, and $K$ is given as the sum of the displayed entries (it agrees with the exact value to $10^{-8}$). 
Adding the unknowns, each row below is one equation, $\sum(\text{coefficient})\times(\text{unknown})+K=0$, for the nine unknowns $f_{0,1,2}$, $g_{0,1,2}$, $h_{0,1,2}$ (coefficients rounded and blank means the corresponding coefficient is absent):
\begin{center}\resizebox{\textwidth}{!}{\begin{tabular}{ll|ccc|ccc|ccc|c}
\toprule
$y_*$ & pole order & $f_0$ & $f_1$ & $f_2$ & $g_0$ & $g_1$ & $g_2$ & $h_0$ & $h_1$ & $h_2$ & $K$\\
\midrule
$\frac{20}{27}$ & 5th &  &  &  &  &  &  &  &  & $-0.0988$ & $0$\\
 & 4th &  &  &  &  &  & $-0.0988$ &  & $0.0185$ & $-0.315$ & $0$\\
 & 3rd &  &  & $-0.0658$ &  & $0.0247$ & $-0.199$ & $-0.00463$ & $0.0622$ & $-0.200$ & $0.000514$\\
 & 2nd &  & $0.0247$ & $0.0003$ & $-0.00926$ & $0.0569$ & $0.0236$ & $-0.0180$ & $0.0362$ & $0.0467$ & $0.00263$\\
 & 1st & $-0.0185$ & $-0.00474$ & $0.0145$ & $-0.0329$ & $-0.0131$ & $0.0143$ & $-0.0101$ & $-0.0114$ & $-0.0090$ & $-0.0358$\\
\midrule
$\frac{56}{27}$ & 5th &  &  &  &  &  &  &  &  & $-14.18$ & $0$\\
 & 4th &  &  &  &  &  & $-8.507$ &  & $1.013$ & $-19.41$ & $0$\\
 & 3rd &  &  & $-3.403$ &  & $0.810$ & $-7.229$ & $-0.0965$ & $1.547$ & $-3.939$ & $0.0107$\\
 & 2nd &  & $0.486$ & $0.233$ & $-0.116$ & $0.856$ & $0.756$ & $-0.182$ & $0.278$ & $0.702$ & $0.0192$\\
 & 1st & $-0.139$ & $-0.0564$ & $0.0455$ & $-0.205$ & $-0.120$ & $0.0166$ & $-0.0262$ & $-0.0616$ & $-0.0676$ & $-0.256$\\
\midrule
$\frac{110}{27}$ & 5th &  &  &  &  &  &  &  &  & $-345.0$ & $0$\\
 & 4th &  &  &  &  &  & $-147.9$ &  & $12.94$ & $-285.6$ & $0$\\
 & 3rd &  &  & $-42.25$ &  & $7.394$ & $-75.39$ & $-0.647$ & $12.44$ & $-26.01$ & $0.0719$\\
 & 2nd &  & $3.169$ & $2.731$ & $-0.555$ & $4.953$ & $6.127$ & $-0.808$ & $0.971$ & $3.635$ & $0.0264$\\
 & 1st & $-0.475$ & $-0.264$ & $0.0425$ & $-0.658$ & $-0.474$ & $-0.104$ & $-0.0420$ & $-0.164$ & $-0.228$ & $-0.837$\\
\bottomrule
\end{tabular}}\end{center}
The cancellation of the fifth-order poles at $y=20/27$, $56/27$ and $110/27$ gives $h_2=0$. The fourth-order poles then fix the ratio $h_1/g_2$, but to incompatible values: $5.34$ at $y=20/27$, $8.40$ at $y=56/27$ and $11.4$ at $y=110/27$. Hence $g_2=h_1=0$. The remaining six unknowns are determined by the third-, second- and first-order poles at $y=20/27$ and $y=56/27$. At $y=110/27$ no unknown is left, and the three remaining residues do not cancel: they are approximately $-0.52$, $-0.15$ and $0.04$ for the third-, second- and first-order poles. The twist-two and twist-four data alone are therefore inconsistent with locality at $O(\epsilon^6)$, and new towers of higher twist must be included.

\subsection{$\mathcal{N}=4$ Stress tensor bootstrap}
We now apply the same locality equations to the four-point function of the stress-tensor multiplet in $\mathcal N=4$ SYM at large central charge $c$. At $O(1/c^2)$ (one loop in the dual supergravity) the infinite towers of double-trace operators all contribute simultaneously, and their data are complicated by operator mixing \cite{Alday:2017xua, Aprile:2017xsp}. We examine how much of these data is fixed by locality alone.
 
\subsubsection{One-loop data}
We follow the conventions of \cite{Alday:2017vkk}. The correlator $\langle\mathcal O_2\mathcal O_2\mathcal O_2\mathcal O_2\rangle$ is determined by a reduced function $\mathcal H(u,v)$, which admits a decomposition
\begin{equation}
\mathcal H(u,v)=\sum_{\Delta,\ell}a_{\Delta,\ell}\,g_{\Delta,\ell}(u,v),\qquad
g_{\Delta,\ell}=r_{\frac{\Delta+\ell+4}{2}}\,r_{\frac{\Delta-\ell+2}{2}}\,u^{-2}\,\tilde g_{\Delta+4,\ell}(u,v),\qquad r_h=\frac{\Gamma(h)^2}{\Gamma(2h-1)},
\end{equation}
where $\tilde g$ is an ordinary four-dimensional conformal block. The long double-trace operators have
\begin{equation}
\Delta_{n,\ell}=4+2n+\ell+\frac{\gamma^{(1)}_{n,\ell}}{c}+\frac{\gamma^{(2)}_{n,\ell}}{c^2}+\dots,\qquad a_{n,\ell}=a^{(0)}_{n,\ell}+\frac{a^{(1)}_{n,\ell}}{c}+\dots,
\end{equation}
with $\ell$ even. At $O(1/c^2)$ the protected part of the correlator and the inhomogeneous terms in the crossing equation drop out, and the function $\mathcal F\equiv u^2\mathcal H^{(2)}$ satisfies
\begin{equation}
\mathcal F(u,v)=\Big(\frac uv\Big)^4\mathcal F(v,u),\qquad
\mathcal F(u,v)=\sum_{n,\ell}A_{n,\ell}\,\tilde g_{8+2n+\ell+\gamma,\ell}(u,v),\qquad A_{n,\ell}\equiv r_{\ell+n+4}\,r_{n+3}\,a_{n,\ell}.
\label{eq:N4crossing}
\end{equation}
This is exactly the crossing equation of a scalar with $\Delta_\phi=4$ in $d=4$, and the exchanged operators have twist $8+2n+\gamma=2\Delta_\phi+2n+\gamma$. We can apply the generating function of Section~\ref{subsection:$e^4$ WF analysis} with $\Delta_\phi=4$ and $d=4$. As in the $\epsilon$ expansion, each tower enters the generating function through the factor $\Gamma^{-2}(\Delta_\phi-\frac{\tau}{2}-k)$. With $\tau=8+2n+\gamma$ this gives
\begin{equation}
\frac{1}{\Gamma^2\!\big(-n-k-\frac{\gamma}{2}\big)}=\frac{\big((n+k)!\big)^2}{4}\,\gamma^2+O(\gamma^3).
\end{equation}
At $O(1/c^2)$ only the square of the tree-level anomalous dimension survives.
The locality equations at this order therefore involve a single set of data,
\begin{equation}
\big\langle a^{(0)}(\gamma^{(1)})^2\big\rangle_{n,\ell}\equiv\sum_{i}a^{(0)}_{n,\ell,i}\big(\gamma^{(1)}_{n,\ell,i}\big)^2 .
\end{equation}
The average is over the operators that are degenerate at $c=\infty$. At twist $4+2n$ these are $[\mathcal O_p\mathcal O_p]_{n+2-p,\ell}$ with $p=2,\dots,n+2$, so the tower $n$ contains $n+1$ operators which split at $O(1/c)$. As a result, $\langle a^{(0)}(\gamma^{(1)})^2\rangle$ is not determined by the averaged tree-level data $\langle a^{(0)}\gamma^{(1)}\rangle$. Its computation in \cite{Alday:2017vkk} requires solving this mixing problem, using the tree-level correlators $\langle\mathcal O_2\mathcal O_2\mathcal O_p\mathcal O_p\rangle$.
 
The only exception is the lowest tower $n=0$, which contains only $[\mathcal O_2\mathcal O_2]_{0,\ell}$ and has no mixing. Its data follow from tree level,
\begin{equation}
\big\langle a^{(0)}(\gamma^{(1)})^2\big\rangle_{0,\ell}=\frac{1152}{J^2-6},\qquad J^2\equiv(\ell+n+4)(\ell+n+3).
\label{eq:N4tower0}
\end{equation}
In this normalisation the generalised free field coefficients, summed over the degenerate operators, are $\langle a^{(0)}\rangle_{n,\ell}=2(\ell+1)(\ell+2n+6)=2\big(J^2-(n+2)(n+3)\big)$, and the averaged tree-level data are $\langle a^{(0)}\gamma^{(1)}\rangle_{n,\ell}=-2\kappa_n$ \cite{Alday:2017vkk}, with $\kappa_n$ given in (\ref{eq:N4leading}) below. Eq.~(\ref{eq:N4tower0}) is the only input we use. We write the large-spin expansion of every tower in powers of the conformal spin,
\begin{equation}
\big\langle a^{(0)}(\gamma^{(1)})^2\big\rangle_{n,\ell}=\sum_{j\ge1}\frac{b_{n,j}}{J^{2j}},\qquad b_{0,j}=1152\cdot6^{\,j-1}.
\label{eq:N4bnj}
\end{equation}
The coefficients $b_{n,j}$ with $n\ge1$ are the unknowns. Since $r_{\ell+n+4}\sim4^{-\ell}\ell^{1/2}$, every tower behaves as $A_{n,\ell}\langle\gamma^2\rangle\sim4^{-\ell}\ell^{-3/2}$ at large spin, with no logarithms. For the level-$k$ descendants of the tower $n$,
\begin{equation}
\tau_k=\frac{8+2n}{2}+k-\frac{2\Delta_\phi}{3}=n+k+\frac43 .
\end{equation}
This depends only on $n+k$: the level-$k$ descendants of the tower $n$ sit at the same $\tau_k$ as the primaries of the tower $n+k$. In analogy with Section~\ref{subsection:$e^4$ WF analysis} we define
\begin{equation}
\sigma_k(y)=\Big(k+\frac43\Big)\left[\sqrt{1+\frac{4y}{(k+\frac43)^3}}-1\right]-\frac83 .
\end{equation}
The $r$-th inverse-spin term of the large-spin sum then produces a pole when $\sigma_{n+k}=r$, namely at
\begin{equation}
y=y_{n+k,r},\qquad y_{K,r}\equiv\frac{(3K+4)(3r+8)(6K+3r+16)}{108}.
\label{eq:N4poles}
\end{equation}
All the singularities are simple poles, since the data contain no $\log\ell$. Three properties organise the resulting equations:
\begin{itemize}
\item \emph{Reciprocity.} As for the twist-two sector in the Wilson--Fisher case, the residues at odd $r$ cancel identically for data of the form (\ref{eq:N4bnj}), i.e.\ expandable in $1/J^2$; this holds separately for each power $J^{-2j}$. Only even orders $r=2s$ carry information. The coefficient $b_{n,j}$ first appears at $r=2(j-1)$.
\item \emph{Crossing pairs.} Since $\tau_k$ depends only on $n+k$, every pole is labelled by $K=n+k$ and by the large-spin order $r$, as in (\ref{eq:N4poles}). For even orders the pole positions satisfy
\begin{equation}
y_{N,2M}=y_{M,2N}.
\label{eq:N4pair}
\end{equation}
The term of order $\ell^{-2M}$ of the towers with $n+k=N$ therefore sits at the same point as the term of order $\ell^{-2N}$ of the towers with $n+k=M$. Locality requires the total residue at each such pair $\{y_{N,2M},y_{M,2N}\}$ to vanish.
\item \emph{Kernel zero.} On the diagonal $M=N$ the two members coincide, and one finds $z=y/\tau_k^3=2$. The factor $(2-z)$ of the kernel then removes the pole, exactly as in the Wilson--Fisher case. The diagonal points $y_{N,2N}$ give no equation.
\end{itemize}
The first non-trivial point is $y_{1,0}=y_{0,2}=\frac{308}{27}$. Here three contributions collide: the primary of the tower $n=1$ at leading order, the $k=1$ descendant of the tower $n=0$ at leading order, and the primary of the tower $n=0$ at second order. Cancellation of the total residue gives, up to an overall normalisation,
\begin{equation}
\tfrac{5}{768}\,b_{0,1}+\tfrac{5}{1152}\,b_{0,2}-\tfrac{1}{768}\,b_{1,1}=0
\quad\Longrightarrow\quad b_{1,1}=5\,b_{0,1}+\tfrac{10}{3}\,b_{0,2}=28800 .
\end{equation}
At the next pair, $y_{2,0}=y_{0,4}=\frac{560}{27}$,
\begin{equation}
\tfrac{9}{700}\,b_{0,1}+\tfrac{1}{100}\,b_{0,2}+\tfrac{1}{1800}\,b_{0,3}-\tfrac{1}{500}\,b_{1,1}-\tfrac{1}{5250}\,b_{2,1}=0
\quad\Longrightarrow\quad b_{2,1}=259200 .
\end{equation}
The diagonal point $y_{1,2}=\frac{686}{27}$ gives no equation. The first pair between two unknown towers is $y_{1,4}=y_{2,2}=\frac{1190}{27}$, which gives
\begin{equation}
b_{1,3}=-6\,b_{1,2}+\tfrac87\,b_{2,2}+\tfrac{2073600}{7}.
\label{eq:N4b13}
\end{equation}
This is one relation between coefficients of two different towers. Neither of them is fixed separately. The pattern of these equations holds in general. The pair $\{y_{N,0},y_{0,2N}\}$ contains only one unknown, $b_{N,1}$, since the tower $n=0$ is known to all orders. Solving these equations successively gives
\begin{equation}
b_{n,1}=2\kappa_n^2,\qquad \kappa_n=(n+1)(n+2)(n+3)(n+4),
\label{eq:N4leading}
\end{equation}
i.e.\ $b_{n,1}=1152,\ 28800,\ 259200,\ 1411200,\ 5644800,\ 18289152$ for $n=0,\dots,5$. Thus $\langle a^{(0)}(\gamma^{(1)})^2\rangle_{n,\ell}\to2\kappa_n^2/J^2$ at large spin, for every tower, with the $n=0$ tower as the only input. For $N\neq M$, both $\ge1$, the pair $\{y_{N,2M},y_{M,2N}\}$ gives one linear relation between $b_{N,M+1}$ and $b_{M,N+1}$, such as (\ref{eq:N4b13}). Both results agree with the formula (3.15) of \cite{Alday:2017vkk}, which satisfies all the locality equations; we checked this at all collision points involving towers $n\le5$ through $O(J^{-12})$. Each off-diagonal pair has two unknowns and one equation, and each diagonal point has one unknown and no equation. Locality therefore leaves one free number per unordered pair $\{N,M\}$ with $N,M\ge1$. A convenient choice of free data is
\begin{equation}
b_{n,2},\ b_{n,3},\ \dots,\ b_{n,n+1}\qquad\text{for the tower }n,
\label{eq:N4free}
\end{equation}
i.e.\ $n$ numbers for the tower $n$. All the higher coefficients $b_{n,j}$ with $j\ge n+2$ then follow, and they mix the different towers as in (\ref{eq:N4b13}). The last of these numbers, $b_{n,n+1}$, is the diagonal coefficient removed by the zero in the kernel.
The formula (3.15) of \cite{Alday:2017vkk} can be written as
\begin{equation}
\frac{\big\langle a^{(0)}(\gamma^{(1)})^2\big\rangle_{n,\ell}}{\big\langle a^{(0)}\big\rangle_{n,\ell}}
=\sum_{p=2}^{n+2}\frac{\alpha_p\,\kappa_n^2}{\big(J^2-(n+2)(n+3)\big)^2}\prod_{k=2}^{p-1}\frac{(n+2)(n+3)-k(k+1)}{J^2-k(k+1)} .
\label{eq:ACH315}
\end{equation}
The $p=2$ term, with $\alpha_2=1$, gives $\langle a^{(0)}(\gamma^{(1)})^2\rangle=\langle a^{(0)}\gamma^{(1)}\rangle^2/\langle a^{(0)}\rangle=2\kappa_n^2/\big(J^2-(n+2)(n+3)\big)$. It is therefore the answer one would obtain if each tower contained a single operator. The terms with $p\ge3$ give the spread of the anomalous dimensions within the tower, $\langle a^{(0)}(\gamma^{(1)})^2\rangle-\langle a^{(0)}\gamma^{(1)}\rangle^2/\langle a^{(0)}\rangle$. In \cite{Alday:2017vkk} the term $p$ arises from the intermediate states $[\mathcal O_p\mathcal O_p]$ in the mixing sum, and $\alpha_p=p^2(p^2-1)/12$. Each factor in the product falls off as $1/J^2$, so the term $p$ first contributes at order $J^{-2(p-1)}$. In terms of (\ref{eq:N4bnj}):
\begin{itemize}
\item The leading coefficient $b_{n,1}$ comes from the $p=2$ term only. Locality fixes it, and in particular fixes $\alpha_2=1$. At leading large spin the mixing is invisible, and locality reproduces the averaged result.
\item The new constant $\alpha_{n+2}$ of the tower $n$ first appears in $b_{n,n+1}$, which is exactly the diagonal coefficient left free by the kernel zero. This is read off by expanding (\ref{eq:ACH315}) at large $J$; it is not a locality equation. For example, for $n=1$ the expansion gives $b_{1,1}=28800$, independent of $\alpha_3$ and fixed by locality, and $b_{1,2}=172800\,(2+\alpha_3)$, which locality leaves free. Knowing the free number $b_{1,2}$ is therefore the same as knowing $\alpha_3$.
\end{itemize}
\subsubsection{Two-loop data}
We now move to the next order, $O(1/c^3)$, i.e.\ two loops in supergravity. We show that the double-trace operators alone meet the same obstruction as the twist-two and twist-four data at $O(\epsilon^6)$ in the Wilson--Fisher theory. A new tower of operators must therefore appear at this order, which we identify with the triple traces, consistently with \cite{Drummond:2022dxw}. The new double-trace data that enter at this order appear through the moments
\begin{equation}
    \mathcal{P}_{n,\ell}=\big\langle a^{(1)} (\gamma^{(1)})^2+2 a^{(0)}\gamma^{(1)}\gamma^{(2)}\big\rangle_{n,\ell},\qquad\mathcal{T}_{n,\ell}=\big\langle a^{(0)}(\gamma^{(1)})^3 \big\rangle_{n,\ell}.
\end{equation}

The tower $n=0$ contains the single operator $[\mathcal O_2\mathcal O_2]_{0,\ell}$, so its moments involve no averaging over degenerate operators. The cubic moment is tree-level data:
\begin{equation}
\mathcal T_{0,\ell}=\langle a^{(0)}\rangle_{0,\ell}\Big(\frac{-24}{(\ell+1)(\ell+6)}\Big)^3=\frac{-27648}{\big((\ell+1)(\ell+6)\big)^2}.
\label{eq:T0}
\end{equation}
The quadratic moment $\mathcal P_{0,\ell}=a^{(1)}(\gamma^{(1)})^2+2a^{(0)}\gamma^{(1)}\gamma^{(2)}$ involves three tree-level quantities, $a^{(0)}_{0,\ell}=2(\ell+1)(\ell+6)$, $\gamma^{(1)}_{0,\ell}=-24/((\ell+1)(\ell+6))$ and $a^{(1)}_{0,\ell}=\frac12\partial_n\langle a^{(0)}\gamma^{(1)}\rangle\big|_{n=0}=-50$ \cite{Alday:2017vkk}, and the one-loop anomalous dimension $\gamma^{(2)}_{0,\ell}$. Locality does not constrain $\gamma^{(2)}_{0,\ell}$, it is fixed by the Polyakov conditions. We take it from the direct computation of the one-loop spectrum \cite{Drummond:2022dxw},
\begin{equation}
\eta^{(2)}_{2,\ell}=\frac{1344(\ell-7)(\ell+14)}{(\ell-1)(\ell+1)^2(\ell+6)^2(\ell+8)}-\frac{2304(2\ell+7)}{(\ell+1)^3(\ell+6)^3},
\end{equation}
in the conventions $\Delta=\Delta^{(0)}+2a\eta^{(1)}+2a^2\eta^{(2)}+\dots$, $a=1/(4c)$. Of this result we use only two qualitative properties: $\gamma^{(2)}_{0,\ell}$ is rational in $\ell$, with no $\log\ell$, and it falls off as $J^{-4}$. Hence $\mathcal P_{0,\ell}$ is a rational function of $\ell$ falling off as $J^{-4}$, and so is $\mathcal T_{0,\ell}$. In the locality equations we keep the rational coefficients of $\mathcal P_0$ as unknowns.
Consider the first point at which the tower zero contributes, $y_{0,2}=y_{1,0}=\frac{308}{27}$. The moment $\mathcal T_0$ produces a double pole there. Within the tower zero only a $\log\ell$ term in $\mathcal P_0$ could cancel it, and there is none. The double pole must therefore be cancelled by the other members of this collision point, which are all at the leading order $r=0$ of $y_{1,0}$. We label the towers by their physical twist $4+2n$. The members are then the primary of twist six and the level-one descendants of twist four. The latter would require $J^{-2}$ terms in the tower-zero data, which are absent. What remains is a contribution at twist six, at the leading order $r=0$. Since $r=0$ corresponds to a fall-off $1/J^2$, and a double pole requires a logarithm, the unknown twist-six sector must contain
\begin{equation}
\sum_{\text{new operators of twist }6}\big\langle a\gamma^2\big\rangle_{\ell}\Big|_{1/c^3}\simeq\frac{D_1\log J+c_1}{J^2}+O(J^{-3}).
\label{eq:triple1}
\end{equation}
 
Here the sum runs over the operators of twist six, beyond the double traces, that contribute at $O(1/c^3)$; $D_1$ is the coefficient of the logarithm and $c_1$ the non-logarithmic coefficient.
The power of $J$ is not an assumption here: it is dictated by locality, exactly as the power $\ell^{-3/2}$ of the twist-four data was dictated by the pole at $y=\frac{20}{27}$ at $O(\epsilon^4)$. Any other power would place the pole of this sector at a point where nothing cancels it.

The same argument applies at every crossing pair $\{y_{0,2N},y_{N,0}\}$, $N\ge1$. The term of order $J^{-2(N+1)}$ of the twist-four data produces a double pole at $y_{0,2N}$, which coincides with the leading pole $y_{N,0}$ of twist $4+2N$. Cancellation requires a new sector at that twist,
\begin{equation}
\sum_{\text{new operators of twist }4+2N}\big\langle a\gamma^2\big\rangle_{\ell}\Big|_{1/c^3}\simeq\frac{D_N\log J+c_N}{J^2}+O(J^{-3}),\qquad N=1,2,3,\dots
\label{eq:triple}
\end{equation}
Once these sectors are present the system is consistent, and locality fixes the coefficient of the logarithm in every one of them:
\begin{equation}
D_N=\frac{48}{5}\,\kappa_N^2\,\big(2H_{N+2}-3\big),\qquad
D_1=92160,\quad D_2=1451520,\quad D_3=10612224,\quad D_4=51480576,
\label{eq:DN}
\end{equation}
with $H_n$ the harmonic numbers. Locality determines the fall-off and the coefficient of the new sector, but not which operators carry it, since all operators of twist $4+2N$ share the same poles. The double-trace operators cannot carry it. By large-spin perturbation theory, the anomalous dimensions at large spin are generated by crossed-channel exchanges, an exchange of twist $\tau'$ contributing $\sim J^{-\tau'}$. At tree level the lightest exchange is the stress-tensor multiplet, of twist two, so $\gamma^{(1)}_i\sim J^{-2}$ for every eigenvalue. Its OPE coefficient is protected and receives no $1/c^2$ correction, so at one loop the leading sources are the double traces of twist four in the crossed channel, and $\gamma^{(2)}_i\sim J^{-4}$. Together with $a^{(0)}\sim J^2$ and $a^{(1)}\sim J^0$, this gives
\begin{equation}
\mathcal P_{n,\ell}\sim J^{-4},\qquad \mathcal T_{n,\ell}\sim J^{-4}\qquad\text{(double traces, all }n\ge0).
\end{equation}
For $n=0$ this is explicit (eq.~(\ref{eq:T0}) and \cite{Drummond:2022dxw}). For $\mathcal T_{n\ge1}$ it follows from the tree-level eigenvalues $\gamma^{(1)}_i\sim J^{-2}$ and weights $a^{(0)}_i\sim J^2$, and for $\mathcal P_{n\ge1}$ from the power counting above. The double-trace moments therefore fall off one power of $J^{-2}$ faster than (\ref{eq:triple}) requires. The two-loop double-trace data first appear at $r=2$ and never reach the leading-order points $y_{N,0}$. This conclusion does not depend on the logarithmic content of the double-trace data. We repeated the scan allowing $\mathcal P_n$ and $\mathcal T_n$, for all $n\ge1$, to carry up to $\log\ell$ and then up to $\log^2\ell$ on top of their $J^{-4}$ fall-off. The sequence of inconsistent points is unchanged. Logarithms change the order of the poles at $y_{n+k,r}$ with $r\ge2$, but they never reach the points $y_{N,0}$, which only receive $J^{-2}$ data.

The natural candidates for the new sector are the triple-trace operators $[\mathcal O_2\mathcal O_2\mathcal O_2]_{m,\ell}$ of twist $6+2m$. Their OPE coefficients with $\mathcal O_2\times\mathcal O_2$ are $C^2=O(1/c)$ and their anomalous dimensions are $O(1/c)$, so they first enter the generating function at $O(1/c^3)$, through $\langle C^2\gamma^2\rangle$; a $\gamma^3$-type term would be $O(1/c^4)$, which is why the double pole must come from a logarithm. Their twists coincide with those of the double-trace towers $n=m+1$, so they sit on the same poles, and (\ref{eq:triple}) is a prediction for their summed contribution, normalised as the double traces (the coefficient of $r_{\bar h}r_h\,u^{-2}\tilde g_{\Delta+4,\ell}$). This is consistent with the appearance of triple-trace operators at this order in \cite{Drummond:2022dxw}.

\section{Connection to numerical bootstrap} \label{sec:numerics}
In this section, we briefly comment on the connection between our work and the numerical bootstrap study in CFT. Of course, if particle production is present, then a crossing-symmetric solution will necessarily have it. In numerical study, the extremal cfts, i.e. which saturates the bound, contain double-twist operators. But recently in a study of scalar channel gap maximization in 3d CFT it was shown that the extremal solutions indeed contains another tower which doesn't converge to double twist tower. It's important that these extra states exactly follow from the crossing consditions of a single correlator which we elucidated in this paper. So the study focused on the extremal spectrum of the CFT that appears at the kink and which is very close to 3D Ising model. It was found that the extra towers have tendency to converge towards $(\epsilon\epsilon)_0$ tower with the right order of magnitude of the OPE coefficients. We show the data below which is taken from the paper \cite{Ghosh:2026dse}.
\begin{table}[h]
\centering
\begin{tabular}{c c c c}
\hline
Spin $\ell$ & $\Delta$ & Twist $\tau=\Delta-\ell$ & OPE coefficient \\
\hline
4  & 6.58602463  & 2.58602463 & $7.753959\times10^{-5}$ \\
6  & 8.70329198  & 2.70329198 & $6.119411\times10^{-5}$ \\
8  & 10.82460137 & 2.82460137 & $5.184116\times10^{-5}$ \\
10 & 12.90183241 & 2.90183241 & $4.432511\times10^{-5}$ \\
12 & 14.95267246 & 2.95267246 & $3.752212\times10^{-5}$ \\
14 & 16.98254688 & 2.98254688 & $3.124814\times10^{-5}$ \\
16 & 18.99409259 & 2.99409259 & $2.565642\times10^{-5}$ \\
18 & 21.00733935 & 3.00733935 & $2.149522\times10^{-5}$ \\
\hline
\end{tabular}
\caption{Candidate additional trajectory in the extremal spectrum beyond the double-twist trajectories.
}
\label{tab:multitwist-trajectory}
\end{table}
We have also seen that the higher order perturbation theory force the presence of higher-twist operators but due to the presence of zero in the kernel of our generating function we expect lots of free parameters from $O(\epsilon^6)$ onwards. Therefore the kink observed in the single correlator bootstrap \cite{El-Showk:2012cjh} may not be saturated by a unique solution corresponding to Ising model consistent with the numerical results in \cite{Ghosh:2026dse}.

In the $S$-matrix bootstrap, locality (null) constraints have so far mostly been imposed together with positivity alone. In \cite{Das:2026ckf}, the bootstrap with a graviton pole was studied using positivity and the crossing-symmetric locality constraints (there called $\lambda$-independence constraints), without nonlinear unitarity. The extremal amplitudes display absorption organised gravitationally, suggestive of black holes, but they violate full unitarity, as expected when only positivity is imposed. Adding nonlinear unitarity may change the extremal solutions qualitatively. This is consistent with the picture of this paper. The locality constraints are linear in the absorptive part, so with positivity alone absorption can be generated without a dynamical origin. It is the combination of locality with nonlinear (elastic) unitarity that forces inelasticity, and in Section~\ref{sec:QFT} it fixes the energy at which production sets in and its strength. That scattering implies production in $d\ge3$ is the content of the Aks theorem \cite{Aks:1965qga}, whose assumptions are reviewed in \cite{Correia:2020xtr}. Amplitudes obeying elastic unitarity have been constructed numerically by dispersive iterations of unitarity, with the multi-particle data supplied as input \cite{Tourkine:2023xtu}. Even when these data vanish, crossing of the elastic double spectral density generates particle production, which can be sizeable at strong coupling \cite{Gumus:2026mhb}. It would be interesting to impose the full tower of locality constraints, resummed through the generating function, together with nonlinear unitarity in a numerical bootstrap, and to test whether the onset and strength of production predicted in Section~\ref{sec:QFT} are reproduced.

\section{Outlook}\label{sec:outlook}
In this paper we showed that the locality sum rules of the crossing-symmetric dispersion relation force particle production given the nonzero low energy contribution. In QFT, the elastic two-particle cut produces a singularity in the locality generating function which only an inelastic contribution can cancel. In $\lambda\phi^4$ theory this contribution is the $2\to4$ cut, and locality fixes the energy at which it contributes, its large-spin exponential scale and its singular coefficient. Following the same argument, higher multiparticle cuts are required at higher orders in perturbation theory. In CFT, the same mechanism forces higher multi-twist operators. Locality reconstructs the twist-four data of the Wilson--Fisher theory at $O(\epsilon^4)$ and $O(\epsilon^5)$ up to one constant at each order, and requires new towers at $O(\epsilon^6)$. In $\mathcal N=4$ SYM it fixes the leading large-spin data of all double-trace towers at one loop, and requires triple-trace operators at two loops. None of this has an analogue in one-dimensional CFT or in two-dimensional scattering. There the locality constraints are absent, and nothing prevents a consistent solution without particle production. The parallel between QFT and CFT is summarized below \ref{tab:qft-cft-dictionary}.
\begin{table}[h]
\centering
\renewcommand{\arraystretch}{1.35}
\small
\begin{tabular}{>{\raggedright\arraybackslash}p{0.23\textwidth}
                >{\raggedright\arraybackslash}p{0.32\textwidth}
                >{\raggedright\arraybackslash}p{0.32\textwidth}}
\toprule
 & \textbf{Massive QFT S-matrix} & \textbf{Conformal field theory} \\
\midrule
Spectral decomposition
& Absorptive partial waves labelled by energy $s$ and spin $\ell$
& OPE families labelled by dimension, spin and descendant level \\

Known sector
& Elastic two-particle contribution fixed by lower-order scattering data and
elastic unitarity
& Lower-twist operators or lower multi-twist families whose OPE data are
already known \\

Large-spin information
& Crossed-channel threshold fixes the exponential partial-wave tail
& Twist accumulation and the large-spin OPE expansion fix the corresponding
asymptotic tail \\

Singularity in $\mathcal{G}_r$
& First convergence boundary of the energy--spin integral
& First convergence boundary of the resummed OPE sum \\

Required completion
& Inelastic $2\to n$ absorptive weight
& Higher multi-twist operators and their averaged OPE data \\

What locality fixes
& Crossing orbit, large-spin exponential rate, spin power and singular residue
& Twist sector, large-spin behavior and combinations of higher-twist OPE data \\

What remains undetermined
& Detailed multiparticle amplitude away from the edge
& Finite-spin ambiguities and OPE data invisible to the chosen locality family \\
\bottomrule
\end{tabular}
\caption{The common role of the locality generating function in QFT and CFT.}
\label{tab:qft-cft-dictionary}
\end{table}
This parallel between the locality equations should become
particularly direct in the flat-space limit of AdS. In this limit, the
discrete sum over CFT operators and descendants becomes an integral over the
flat-space absorptive spectrum, while the Mack polynomials reduce to
Gegenbauer partial waves. This should make the role of the locality constraints in particle production equally transparent in QFT and CFT. 
 Now we discuss several directions in which this work can be extended.
 
\subsection*{Inelastic \(S\)-matrix}

Our analysis suggests a natural nonperturbative question. Fix the subtraction
constant
\begin{equation}
c_0=T(4M^2/3,4M^2/3)
\end{equation}
and consider the space of crossing-symmetric amplitudes satisfying the
Mandelstam representation and partial-wave unitarity. Can particle production
be made arbitrarily small, or do the complete locality constraints imply a
strictly positive lower bound? Dispersive iterations of unitarity were developed in
\cite{Tourkine:2023xtu}, and more recent neural implementations have solved
the coupled single- and double-discontinuity equations while also allowing
the genuine multiparticle density to vary \cite{Gumus:2026mhb}. An important
lesson of \cite{Gumus:2026mhb} is that production in a chosen set of low spins can
be suppressed by tuning the multi-particle data, at the cost of a large and oscillatory multi-particle double spectral density. Therefore an
objective truncated at a fixed spin cannot establish the absence of particle
production.

The locality constraints considered here probe a different aspect of the
problem. The infinite families \(W_{-r,m}=0\) can be resummed into generating
functions \(\mathcal G_r(y)\). The elastic sector produces a nonvanishing
endpoint singularity,
\begin{equation}
\mathcal G_{\rm el}(y)
=
K_{\rm el}\,\delta^3\log\delta+\cdots,
\qquad
K_{\rm el}<0,
\end{equation}
which must be cancelled by additional inelastic absorptive contributions on
the same crossing orbit:
\begin{equation}
\sum_i K_{{\rm prod},i}=-K_{\rm el}.
\label{eq:outlook-edge-balance}
\end{equation}
Because this condition probes the complete large-spin tail, the locality
obstruction cannot be avoided by suppressing any finite set of partial waves.
To our knowledge, this resummed endpoint constraint has not yet been
incorporated into dispersive or numerical \(S\)-matrix optimization.

For every amplitude with \(K_{\rm el}\neq0\),
Eq.~\eqref{eq:outlook-edge-balance} requires a nonzero compensating sector.
A strictly positive lower bound over the full space of amplitudes with fixed
\(c_0\) would require the stronger statement
\begin{equation}
\inf_{T\,:\,c_0\ {\rm fixed}}
\lvert K_{\rm el}[T]\rvert>0.
\end{equation}
Establishing this inequality, possibly through a dual functional, would turn
the locality obstruction into a genuinely nonperturbative lower bound on
particle production. We leave this optimization problem for future work.

\subsection*{Twist-two data at $O(\epsilon^5)$ in the Wilson--Fisher theory}

In section~\ref{sec:5loopdata}, we used the locality equations to
determine the combinations of twist-four CFT data that enter the
crossing equations at $O(\epsilon^5)$. These results also provide
input for determining the leading-twist spectrum at the same order.
In particular, substituting the twist-four moments into the Polyakov
conditions allows us to determine the fifth-order anomalous
dimensions $(\gamma^{(5)}_J)$ of the twist-two operators.
The spin-two equation
provides a separate consistency check through stress-tensor
conservation. This illustrates how locality constraints on the
higher-twist sector can be combined with the Polyakov conditions
to determine corrections to the leading-twist spectrum.

The same approach also gives access to further twist-four data.
At higher orders in the $\epsilon$ expansion, the Polyakov
conditions involve additional OPE-weighted moments of the
anomalous dimensions and corrections to the OPE coefficients.
Since the twist-four operators are generally degenerate at the
free point, these equations naturally constrain sums over mixed
operators. They therefore provide information about the
interacting spectrum without requiring a complete resolution of
the mixing problem. We will present the detailed
derivation, the treatment of these subtleties, and the resulting
CFT data in a forthcoming work \cite{GhoshSarkar:InPreparation}.
 
\subsection*{Global symmetry}
 
A natural generalisation of our program is to consider theories with a global symmetry, such as the vector model. The four-point function of the fundamental field then decomposes into the singlet, symmetric-traceless and antisymmetric channels, and crossing mixes them. The locality generating function becomes a vector, one component for each representation. This gives more equations for the same data, and it should allow the twist-four data to be fixed separately in each channel. It will also be interesting to probe the large-$N$ limit at higher orders following the logic presented in this paper. So the method can be tested against both the $\epsilon$- and the $1/N$-expansion. We will present the result elsewhere.
 
\subsection*{Correlators with operators below the double-twist threshold}
At large spin the Mack polynomial grows like $4^\ell$, so the sum over spin in \eqref{eq:generating function}  converges only if the OPE data decay at least as fast. This fails when an infinite tower of spins lies below the double-twist threshold $2\Delta_\phi$ with unsuppressed OPE coefficients. It is the same obstruction that prevents a non-perturbative Mellin amplitude from existing \cite{Penedones:2019tng}. We show below with few examples which suggest the locality equations still hold, provided each spin sum is defined by analytic continuation in its large-spin exponent. Equivalently, one inserts $r^\ell$ and keeps the finite part as $r\to1$. With this definition every large-spin term contributes exactly the singular part \eqref{eq:spin-sum-pole}, and the pole-by-pole analysis of Section~\ref{sec:CFT} goes through unchanged. Also a family with $\tau_k<0$ is then reached through the other branch of the square root in $F_{\ell,k}(1+4z)$, i.e.\ $s_2\to-\tau_k-s_2$, which is allowed because the residues are symmetric under $s_2\leftrightarrow s_3$.

\paragraph{2d Ising.}
In $\langle\sigma\sigma\sigma\sigma\rangle$ the quasi-primaries of the identity Virasoro module ($T$, $:\!TT\!:$, \dots) have twist zero, below $2\Delta_\sigma=\tfrac14$. Their contribution can be resummed in closed form and subtracted in a crossing-symmetric way. The result is the amplitude \cite{Penedones:2019tng}
\begin{equation}
M=-\sqrt{\tfrac2\pi}\,\prod_i\frac{\Gamma(2\gamma_i-\frac14)}{\Gamma(\gamma_i)^2}.
\end{equation}
Each Mellin pole now carries an entire twist family, with a resummed residue. The large-spin poles of our generating function become explicit crossed-channel poles of these residues, and we have checked that crossing pairs cancel exactly. This includes the twist-zero pole. Because its $\tau_k$ is negative, it is reached through the second root $s_2\to-\tau_k-s_2$.

\paragraph{$\phi^2$ in the Wilson--Fisher theory.}
In $\langle\phi^2\phi^2\phi^2\phi^2\rangle$ the twist-two currents lie below threshold ($\tau_0=-\tfrac13$).
\begin{itemize}
\item {Free theory.} All higher twists drop out exactly. The twist-two sum is the Mellin-space image of the polynomial $u(1+1/v)$, and it converges nowhere. In any analytic regularisation it vanishes identically.
\item \emph{$O(\epsilon)$.} The equations are satisfied, but trivially. The only transcendental term, $u\bar D_{1111}$, turns out to be the dimension-shifted block of $\phi^2$ itself.
\item \emph{$O(\epsilon^2)$.} This is the first genuine test. Conserved currents give no poles of their own, so all poles come from the $O(\epsilon^2)$ twist-two data of \cite{Bertucci:2022ptt} and from the towers of twist $4+2n$ through $\langle a\tilde\gamma^2\rangle$, with $\tilde\gamma=\tau-2\Delta_{\phi^2}$.
\end{itemize}
At $O(\epsilon^2)$, cancellation at the points $y^*=-\tfrac2{27},-\tfrac{20}{27},\dots$ fixes the leading large-spin data of every tower. For example, the logarithmic terms are
\begin{equation}
\langle a\tilde\gamma^2\rangle_{4+2n}\supset\epsilon^2\,4^{-\ell}\ell^{1/2}\log\ell\;\frac{8\sqrt\pi}{9}\,\frac{n!}{8^n(2n-1)!!}.
\end{equation}
We tested these predictions numerically against an independent computation. We diagonalised the one-loop $\phi^4$ dilatation operator on four-field operators: on the light ray for twist four, and in the full four-dimensional oscillator representation for twist six. The twist-four logarithmic coefficient agrees to $2\times10^{-6}$. For twist six, both the logarithmic and the constant term agree to five digits. In some cases, operators below threshold do not enter the locality equations at all. In $\phi^3$ theory in $d=6+\epsilon$ the field $\phi$ appears in $\phi\times\phi$ below threshold, which is why a non-perturbative Mellin amplitude does not exist \cite{Penedones:2019tng}. However, $\phi$ has spin zero, while the spin sums in $M_{-1,m}$ start at $\ell=2m-2\geq2$, so it decouples and the equations hold without regularisation. We checked this against the data of \cite{Goncalves:2018nlv}: at $O(\epsilon^2)$ every crossing pair cancels exactly. At $O(\epsilon^3)$, as in the Wilson--Fisher theory at $O(\epsilon^6)$, the data require a twist-six tower, whose large-spin data locality fixes up to one constant. A complete treatment, including subleading orders, higher towers is left for future work. It will also be useful to have a general crossing symmetric dispersive sum rules for mixed and spinning correlators as well. 

\begin{acknowledgement}
We thank Aninda Sinha for comments on the draft. We also thank Apratim Kaviraj and Ahmadullah Zahed for discussions. The question addressed here was motivated by a series of works in one dimension by one of us (KG) with Miguel F.~Paulos, and we thank him for his input on this point. NCS would like to thank Arnab Kundu for useful discussions and insightful comments. OpenAI Codex was used for polishing the draft, checking the grammar, and performing some algebraic checks. The authors take full responsibility for the calculations and results presented in this paper.
\end{acknowledgement}

\appendix
\section{Numerical Tests of the Dispersion Relations}\label{numericaltest}
In this appendix, we test the singularity-free dispersion relation proposed in \cite{Song:2023quv} against the  dispersion relation derived in this work. We consider the $O(3)$ Mellin amplitude and compare the corresponding pole expansions with the exact amplitudes, evaluated using the expressions given in \cite{Bose:2020cod, Zahed:2021fkp}. We first show that the pole expansions obtained from Eq.~(12) of \cite{Song:2023quv} do not reproduce the exact amplitudes. We then demonstrate that the pole expansions following from our dispersion relation, \eqref{ourDR}, reproduce the exact results with good accuracy.

We consider the following decomposition of the $O(3)$ Mellin amplitude into its singlet (S), antisymmetric (A), and symmetric-traceless (T) components:

\begin{equation}\label{amplitude}
\begin{split}
   & M^S(s_1,s_2)=\frac{3}{2}(A(s_1,s_2)+A(s_1,s_3))-\frac{1}{2}A(s_2,s_3)\\
   & M^T(s_1,s_2)=A(s_2,s_3)\\
   & M^A(s_1,s_2)=-\left(A(s_1,s_2)-A(s_1,s_3)\right)
    \end{split}
\end{equation}

where,
\begin{equation}
    A(s_i,s_j)=A(s_i|s_j,s_k)=\frac{\Gamma(\frac{1}{2}-\frac{s_i}{2})\Gamma(\frac{1}{2}-\frac{s_j}{2})}{\Gamma(\frac{s_k}{2})}. 
\end{equation}
with $i,\;j,\;k=\{1,\;2,\;3\}$ and $s_{1}+s_{2}+s_{3}=0$.

\subsection{Pole expansion from the singularity-free dispersion relation}\label{numricaltestSONG}

We first evaluate the pole expansion obtained from the singularity-free dispersion relation, Eq.~(12) of \cite{Song:2023quv}. Tables~\ref{MS_SingFree}--\ref{MT_SingFree} compare the resulting amplitudes with the exact $O(3)$ Mellin amplitudes for the singlet, antisymmetric, and symmetric-traceless representations, respectively. The pole expansion is truncated at $k=k_{\max}$, and we show the results for $k_{\max}=500$ and $k_{\max}=1000$.
\begin{table}[H]
    \centering
    \begin{tabular}{|c|c|c|c|c|}
        \hline
        $s_1$ & $s_2$ & Exact & $k_{\max}=500$ & $k_{\max}=1000$\\ \hline
        0.1 & 0.05 & -0.3516940 & -0.36206568 & -0.36206587 \\ \hline
        4.4    &     0.3    &   -8.659382     &   -15.084869   & -15.0852959      \\ \hline
        0.4 & 8.3 & -1.529325 & 1.495898 & 1.494139 \\ \hline
        -0.2 & 6.7 & -2.574174 & 0.3885799 & 0.388519\\ \hline
        5.3 & -3.1 & -2.5223039 & 51.380812 & 51.382007 \\ \hline
        -1.6 & -2.9 & 2.901521 & 7.926448 & 7.927104\\ \hline
        2.6 & 5.9 & -134.344924 & -154.245684 & -154.251195\\ \hline
    \end{tabular}
    \caption{Comparison of the exact singlet amplitude $(M^{S}(s_1 , s_2))$ with the pole expansion obtained from Eq.~(12) of \cite{Song:2023quv}, truncated at $k=k_{\max}$.}
    \label{MS_SingFree}
\end{table}
\begin{table}[H]
    \centering
    \begin{tabular}{|c|c|c|c|c|}
        \hline
        $s_1$ & $s_2$ & Exact & $k_{\max}=500$ & $k_{\max}=1000$\\ \hline
        0.1   &    0.05     &  0.33961614      &    0.33185414895   & 0.33185414896       \\ \hline
        4.4 & 0.3 & 5.839402& 4.022437 & 4.022438 \\ \hline
        0.4   & 8.3    & 16.481632   & 27.312178 & 27.312192\\ \hline
       -0.2& 6.7 & 6.184172 & 2.0172055 & 2.0172058\\ \hline
        5.3 & -3.1 & -0.845317 & -2.545716 & -2.545715\\ \hline
        -1.6 & -2.9 &0.224759 & 7.324463 & 7.324465\\ \hline
        2.6 & 5.9 & -3.834723 & 50.319828 & 50.319864 \\ \hline
    \end{tabular}
    \caption{Comparison of the exact antisymmetric amplitude $(M^A(s_1,s_2))$ with the pole expansion obtained from Eq.~(12) of \cite{Song:2023quv}, truncated at $k=k_{\max}$.}
    \label{MA_SingFree}
\end{table}
\begin{table}[H]
    \centering
    \begin{tabular}{|c|c|c|c|c|}
        \hline
        $s_1$ & $s_2$ & Exact & $k_{\max}=500$ & $k_{\max}=1000$\\ \hline
        0.1   &    0.05   &  0.14838774     &   0.1535738   & 0.1535737      \\ \hline
        4.4 & 0.3 & 4.042630 & 7.255980 & 7.255811 \\ \hline
        0.4   & 8.3    & 1.026230   & -0.483864 & -0.484566\\ \hline
       -0.2 & 6.7 & 0.574464 & -0.906849 & -0.906873\\ \hline
        5.3 & -3.1 & 0.614959 & -26.338342 & -26.337869\\ \hline
        -1.6 & -2.9 &-0.471685 & -2.985114 & -2.9848509\\ \hline
        2.6 & 5.9 & -18.683358 & -8.725006 & -8.727199 \\ \hline
    \end{tabular}
    \caption{Comparison of the exact symmetric-traceless amplitude $(M^T(s_1,s_2))$ with the pole expansion obtained from Eq.~(12) of \cite{Song:2023quv}, truncated at $k=k_{\max}$.}
    \label{MT_SingFree}
\end{table}
As shown in Tables~\ref{MS_SingFree}--\ref{MT_SingFree}, increasing the truncation parameter from $k_{\max}=500$ to $k_{\max}=1000$ does not improve the agreement with the exact amplitudes. In several cases, the pole expansion differs substantially from the exact result, indicating that the discrepancy is not removed simply by increasing the number of terms retained in the expansion.

\subsection{Pole expansion from the dispersion relation \eqref{ourDR}} \label{numericaltestOURs}
We now repeat the numerical comparison using the corrected dispersion relation derived in this work, Eq.~\eqref{ourDR}. The results for the singlet, antisymmetric, and symmetric-traceless representations are shown in Tables~\ref{MS_Ours}--\ref{MT_Ours}, respectively. As before, we display the pole expansions truncated at $k_{\max}=500$ and $k_{\max}=1000$, alongside the exact amplitudes.
\begin{table}[H]
    \centering
    \begin{tabular}{|c|c|c|c|c|}
        \hline
        $s_1$ & $s_2$ & Exact & $k_{\max}=500$ & $k_{\max}=1000$\\ \hline
        0.1 & 0.05 & -0.3516940 & -0.3516937 & -0.3516939 \\ \hline
        4.4    &     0.3    &   -8.659382     &   -8.658592   & -8.659078       \\ \hline
        0.4 & 8.3 & -1.529325 &-1.524239 &-1.527384 \\ \hline
        -0.2 & 6.7 & -2.574174 & -2.573393 & -2.573898\\ \hline
        5.3 & -3.1 & -2.5223039 & -2.5163111 & -2.5197631 \\ \hline
        -1.6 & -2.9 & 2.901521 & 2.904123 & 2.902627\\ \hline
        2.6 & 5.9 & -134.344924 & -134.297110 & -134.325432\\ \hline
    \end{tabular}
    \caption{Comparison of the exact singlet amplitude $(M^S(s_1,s_2))$ with the pole expansion obtained from the corrected dispersion relation \eqref{ourDR}, truncated at $k=k_{\max}$.}
    \label{MS_Ours}
\end{table}
\begin{table}[H]
    \centering
    \begin{tabular}{|c|c|c|c|c|}
        \hline
        $s_1$ & $s_2$ & Exact & $k_{\max}=500$ & $k_{\max}=1000$\\ \hline
        0.1   &    0.05     &  0.33961614      &    0.33961608   & 0.33961612       \\ \hline
        4.4 & 0.3 & 5.839402& 5.839235 & 5.839343 \\ \hline
        0.4   & 8.3    & 16.481632   & 16.481635 & 16.481637\\ \hline
       -0.2& 6.7 & 6.184172 & 6.184159 & 6.184167\\ \hline
        5.3 & -3.1 & -0.845317 & -0.845256 & -0.845296\\ \hline
        -1.6 & -2.9 &0.224759 & 0.224790 & 0.224769\\ \hline
        2.6 & 5.9 & -3.834723 & -3.834853 & -3.834735 \\ \hline
    \end{tabular}
    \caption{Comparison of the exact antisymmetric amplitude $(M^A(s_1,s_2))$ with the pole expansion obtained from the corrected dispersion relation \eqref{ourDR}, truncated at $k=k_{\max}$.}
    \label{MA_Ours}
\end{table}
\begin{table}[H]
    \centering
    \begin{tabular}{|c|c|c|c|c|}
        \hline
        $s_1$ & $s_2$ & Exact & $k_{\max}=500$ & $k_{\max}=1000$\\ \hline
        0.1   &    0.05   &  0.14838774     &   0.14838790   & 0.14838780       \\ \hline
        4.4 & 0.3 & 4.042630 & 4.043056 & 4.042791 \\ \hline
        0.4   & 8.3    & 1.026230   & 1.027541 & 1.026750\\ \hline
       -0.2 & 6.7 & 0.574464 & 0.574339 & 0.574419\\ \hline
        5.3 & -3.1 & 0.614959 & 0.617343 & 0.615973\\ \hline
        -1.6 & -2.9 &-0.471685 & -0.470712 & -0.471267\\ \hline
        2.6 & 5.9 & -18.683358 & -18.664643 & -18.675695 \\ \hline
    \end{tabular}
    \caption{Comparison of the exact symmetric-traceless amplitude $(M^T(s_1,s_2))$ with the pole expansion obtained from the corrected dispersion relation \eqref{ourDR}, truncated at $k=k_{\max}$.}
    \label{MT_Ours}
\end{table}

The results in Tables~\ref{MS_Ours}--\ref{MT_Ours} show excellent agreement between the pole expansions obtained from the corrected dispersion relation and the exact $O(3)$ Mellin amplitudes. The agreement is observed in all three representations and improves as the truncation parameter $k_{\max}$ is increased. This numerical comparison supports the necessity of retaining the $\frac{1}{x}$ contribution in the regularization prescription.

\section{Exact Mack polynomial}

The exact Mack polynomial appearing in the Mellin representation is written as
\begin{align}
Q_{\ell,\tau}^{(k)}(s)
&=
\sum_{n=0}^{\ell}
\sum_{m=0}^{\ell-n}
\frac{
(-1)^{m+n} 2^{-\ell} \Gamma(1+\ell)
}{
\Gamma(1+m)\Gamma(1+n)\Gamma(1-m-n+\ell)
}
\nonumber\\
&\quad\times
{}_4F_3\!\left[
\begin{matrix}
-m,\,
1-\frac d2+\frac{\tau}{2},\,
1-\frac d2+\frac{\tau}{2},\,
-1+n+\ell+\tau
\\[2mm]
n+\frac{\tau}{2},\,
-m+\ell+\frac{\tau}{2},\,
2-d+\tau
\end{matrix}
;1
\right]
\nonumber\\
&\quad\times
(-k)_m
\left(-1+\frac d2+\ell\right)_{-m}
\left(-s+\frac{\Delta_\phi}{3}\right)_n
\left(n+\frac{\tau}{2}\right)_{\ell-n}
\nonumber\\
&\quad\times
\left(m+n+\frac{\tau}{2}\right)_{\ell-m-n}
\left(-m+\ell+\frac{\tau}{2}\right)_m
\left(-1+2\ell+\tau\right)_{n-\ell}.
\label{eq:exact-mack}
\end{align}

The integer \(k\) labels the Mellin pole contribution. 

\subsection{Large-spin Expansion}

For the large-spin expansion it is convenient to introduce the shifted
conformal spin
\begin{equation}
J_{m q}^2
=
\left(
\ell - m + \frac{\tau}{2} + \frac{m+q}{2}
\right)
\left(
\ell - m + \frac{\tau}{2} + \frac{m+q}{2} -1
\right).
\label{eq:Jmq-def}
\end{equation}
Equivalently,
\[
J_{m q}^2
=
\left(
\ell+\frac{\tau}{2}+\frac{q-m}{2}
\right)
\left(
\ell+\frac{\tau}{2}+\frac{q-m}{2}-1
\right).
\]

The expansion is organized in inverse powers of \(J_{mq}\), keeping the
integers \(m,q\) fixed while taking \(\ell\) large. The expansion coefficients are built from the generalized Bernoulli, or
Norlund, polynomials. Define
\begin{equation}
c_j(\alpha,\beta)
=
\frac{
\Gamma(\beta-\alpha+2j)
}{
\Gamma(\beta-\alpha)\Gamma(2j+1)
}
B_{2j}^{(1+\alpha-\beta)}
\!\left(
\frac{1+\alpha-\beta}{2}
\right),
\label{eq:cj-def}
\end{equation}
where \(B_n^{(\lambda)}(x)\) denotes the generalized Bernoulli polynomial.

We then define
\begin{equation}
d_r(\alpha,\beta)
=
\sum_{j=0}^{r}
c_j(\alpha,\beta)
\binom{\frac{\alpha-\beta-2j}{2}}{r-j}
\left(
\frac{\alpha+\beta-1}{2}
\right)^{2r-2j}.
\label{eq:dr-def}
\end{equation}
These coefficients encode the large-\(J\) expansion of the ratios of Gamma
functions which appear after rewriting the Mack polynomial in terms of the
shifted conformal spin. The two large-spin contributions share a common prefactor. We define
\begin{align}
\mathcal C_{m q}^{(k)}(\ell,\tau,d)
&=
\frac{
(-1)^m
2^{2-3\ell-\tau}
\sqrt{\pi}\,
\Gamma(1+\ell)
\Gamma(-1+q+\ell+\tau)
\Gamma\!\left(\ell+\frac{\tau}{2}\right)
}{
q!\,
\Gamma(1+m)
\Gamma(1-m+\ell)
\Gamma\!\left(m+\frac{\tau}{2}\right)
\Gamma\!\left(q+\frac{\tau}{2}\right)
\Gamma\!\left(-\frac12+\ell+\frac{\tau}{2}\right)
}
\nonumber\\
&\quad\times
\frac{
(-k)_m
(-m)_q
\left(-1+\frac d2+\ell\right)_{-m}
\left(-m+\ell+\frac{\tau}{2}\right)_m
\left(\frac{2-d+\tau}{2}\right)_q^2
}{
\left(-m+\ell+\frac{\tau}{2}\right)_q
(2-d+\tau)_q
}.
\label{eq:common-prefactor}
\end{align}
Expanding the ${}_4F_3$ in \eqref{eq:exact-mack} as a sum over $q$ and exchanging the order of the sums, the sum over $n$ becomes a terminating ${}_3F_2$ at unit argument. Using the duplication formula for $\Gamma(\ell+\frac\tau2)^2/\Gamma(2\ell+\tau-1)$, the Mack polynomial takes the form
\begin{equation}
Q^{(k)}_{\ell,\tau}(s)=\sum_{m=0}^{\min(k,\ell)}\sum_{q=0}^{m}\mathcal C^{(k)}_{mq}(\ell,\tau,d)\;
{}_3F_2\!\left[\begin{matrix}m-\ell,\;\frac{\Delta_\phi}{3}-s,\;q+\ell+\tau-1\\[1mm] q+\frac\tau2,\;m+\frac\tau2\end{matrix};1\right],
\label{eq:mack-3F2}
\end{equation}
With this notation, following \cite{Dey:2017fab} the large-spin Mack polynomial is written as a sum over
\(m\) and \(q\),
\begin{equation}
Q_{\ell,\tau}^{(k),\text{large}}(s)
=
Q_{\ell,\tau}^{(k),\text{large},(1)}(s)
+
Q_{\ell,\tau}^{(k),\text{large},(2)}(s),
\label{eq:large-mack-total}
\end{equation}
where the two pieces are defined below. The truncation order is denoted by
\(K\).

The first contribution is
\begin{equation}
Q_{\ell,\tau}^{(k),\text{large},(1)}(s)
=
\sum_{m=0}^{k}
\sum_{q=0}^{m}
\mathcal C_{m q}^{(k)}(\ell,\tau,d)
\,
\mathcal H_{m q}^{(1;K)}(s,\Delta_\phi,\ell,\tau),
\label{eq:large-mack-1}
\end{equation}
with
\begin{align}
\mathcal H_{m q}^{(1;K)}
&=
\sum_{r_1=0}^{K}
\sum_{r_2=0}^{K-r_1}
\sum_{n=0}^{K-r_1-r_2}
\frac{
(-1)^n
\Gamma\!\left(n-s+\frac{\Delta_\phi}{3}\right)
\Gamma\!\left(m+\frac{\tau}{2}\right)
\Gamma\!\left(q+\frac{\tau}{2}\right)
}{
n!\,
\Gamma\!\left(-s+\frac{\Delta_\phi}{3}\right)
\Gamma\!\left(m-n+s-\frac{\Delta_\phi}{3}+\frac{\tau}{2}\right)
\Gamma\!\left(-n+q+s-\frac{\Delta_\phi}{3}+\frac{\tau}{2}\right)
}
\nonumber\\
&\quad\times
J_{m q}^{
-\frac{2}{3}
\left(
3r_1+3r_2+3n-3s+\Delta_\phi
\right)
}
\nonumber\\
&\quad\times
d_{r_1}
\!\left(
\frac{2-m-q-\tau}{2},
\frac{-2+m+q+\tau}{2}
\right)
\nonumber\\
&\quad\times
d_{r_2}
\!\left(
-1-n+\frac{m+q}{2}
+s-\frac{\Delta_\phi}{3}
+\frac{\tau}{2},
\frac{
6-3m+6n-3q-6s+2\Delta_\phi-3\tau
}{6}
\right).
\label{eq:H1-large}
\end{align}

The second contribution is
\begin{equation}
Q_{\ell,\tau}^{(k),\text{large},(2)}(s)
=
\sum_{m=0}^{k}
\sum_{q=0}^{m}
\mathcal C_{m q}^{(k)}(\ell,\tau,d)
\,
\mathcal H_{m q}^{(2;K)}(s,\Delta_\phi,\ell,\tau),
\label{eq:large-mack-2}
\end{equation}
where
\begin{align}
\mathcal H_{m q}^{(2;K)}
&=
\frac{
\Gamma\!\left(1-q-\frac{\tau}{2}\right)
\Gamma\!\left(m+\frac{\tau}{2}\right)
\Gamma\!\left(-m+q+\ell+\frac{\tau}{2}\right)
}{
\pi\,\Gamma\!\left(\ell+\frac{\tau}{2}\right)
}
\cos\!\bigl[\pi(m+q)\bigr]
\sin\!\left(\frac{\pi\tau}{2}\right)
\nonumber\\
&\quad\times
\sum_{r_1=0}^{K}
\sum_{r_2=0}^{K-r_1}
\sum_{n=0}^{K-r_1-r_2}
\frac{
(-1)^n
\Gamma\!\left(q+\frac{\tau}{2}\right)^2
\Gamma\!\left(n+q+s-\frac{\Delta_\phi}{3}+\frac{\tau}{2}\right)
}{
n!\,
\Gamma\!\left(-n-s+\frac{\Delta_\phi}{3}\right)^2
\Gamma\!\left(q+s-\frac{\Delta_\phi}{3}+\frac{\tau}{2}\right)
}
\nonumber\\
&\quad\times
J_{m q}^{
-2r_1-2r_2-2n-2q-2s+\frac{2\Delta_\phi}{3}-\tau
}
\nonumber\\
&\quad\times
d_{r_1}
\!\left(
\frac{2-m-q-\tau}{2},
\frac{-2+m+q+\tau}{2}
\right)
\nonumber\\
&\quad\times
d_{r_2}
\!\left(
\frac{
3m-3(2+2n+q+2s)+2\Delta_\phi
}{6},
1-\frac m2+n+\frac q2+s-\frac{\Delta_\phi}{3}
\right).
\label{eq:H2-large}
\end{align}
The truncation parameter \(K\) is implemented through the condition
\[
r_1+r_2+n \leq K.
\]
Thus \(K\) controls the number of inverse-spin corrections retained in the
large-\(J_{mq}\) expansion. At fixed \(K\), the approximation improves as
\(\ell\) becomes large, with \(m,q,n,r_1,r_2\) held fixed.

\section{Saddle point integration}\label{app: saddle}

In this appendix we derive the singular term \eqref{eq:Gelasticsing} and the coefficient \eqref{eq:Kelastic}. We start from \eqref{eq:genfunelaticloc},
\begin{equation}
\mathcal G_{\rm el}(y)\sim\int_{\mu}^{\infty}ds\,D_{\rm el}(s,y)\sum_{\ell\ {\rm even}}\ell^{-7/2}\,r(s,y)^{\ell},
\qquad
r(s,y)=\frac{\lambda(\eta(s,y))}{\lambda(\eta_{\rm el}(s))},
\qquad
\eta(s,y)=\eta_0(s)\sqrt{1+\frac{4y}{\sigma^3}},
\label{eq:app-start}
\end{equation}
with $\sigma=s-\mu/3$, and evaluate it in two steps: first the sum over spin at fixed energy, then the integral over energy near $s_*$.

\paragraph{Spin sum.}
At fixed $s$ the sum converges for $r<1$. Setting $\ell=2n$, it becomes a polylogarithm,
\begin{equation}
\sum_{\ell\ {\rm even}}\ell^{-7/2}r^{\ell}=2^{-7/2}\,{\rm Li}_{7/2}\!\left(r^2\right).
\end{equation}
Near $r=1$ we write $r^2=e^{-w}$, with $w=2(1-r)+O\big((1-r)^2\big)$, and use
\begin{equation}
{\rm Li}_{7/2}(e^{-w})=\Gamma\!\left(-\tfrac52\right)w^{5/2}+\sum_{k\geq0}\zeta\!\left(\tfrac72-k\right)\frac{(-w)^k}{k!}.
\end{equation}
The sum on the right is analytic in $w$, so the only non-analytic term is the first one. Hence
\begin{equation}
\sum_{\ell\ {\rm even}}\ell^{-7/2}r^{\ell}
=\frac12\,\Gamma\!\left(-\tfrac52\right)(1-r)^{5/2}\big(1+O(1-r)\big)+\text{analytic},
\qquad
\Gamma\!\left(-\tfrac52\right)=-\frac{8\sqrt\pi}{15}.
\label{eq:app-spinsum}
\end{equation}

\paragraph{Expansion near the minimum.}
For fixed $s$, $r$ increases with $y$, since $\eta(s,y)$ does and $\lambda$ is monotonic. It reaches $r=1$ on the boundary $y=y_{\rm el}(s)$. Near this boundary
\begin{equation}
1-r(s,y)=\partial_yr\big|_{y=y_{\rm el}(s)}\,\big(y_{\rm el}(s)-y\big)+O\big((y_{\rm el}-y)^2\big),
\qquad
\partial_yr\big|_{y=y_{\rm el}(s)}=\frac{2\,\eta_0(s)^2}{\sigma^3\,\eta_{\rm el}(s)\sqrt{\eta_{\rm el}(s)^2-1}},
\end{equation}
where we used $r=1$ on the boundary, $d\log\lambda/d\eta=(\eta^2-1)^{-1/2}$ and $\partial_y\eta=2\eta_0^2/(\sigma^3\eta)$. The function $y_{\rm el}(s)$ has its unique minimum $y_*$ at $s_*$. With $\delta=1-y/y_*$,
\begin{equation}
y_{\rm el}(s)-y=y_*\,\delta+\tfrac12\,y_{\rm el}''(s_*)\,(s-s_*)^2+\dots,
\end{equation}
and therefore
\begin{equation}
1-r(s,y)\simeq A_*\,\delta+B_*\,(s-s_*)^2,
\qquad
A_*=y_*\,\partial_yr\big|_{(s_*,y_*)},
\qquad
B_*=\frac{A_*\,y_{\rm el}''(s_*)}{2y_*}.
\label{eq:app-AB}
\end{equation}
Both $A_*$ and $B_*$ are positive.

\paragraph{Energy integral.}
For $y$ slightly below $y_*$ we have $r<1$ on the whole contour, and $r$ approaches $1$ only near $s=s_*$. The non-analytic part of $\mathcal G_{\rm el}$ therefore comes from a neighbourhood of $s_*$, where we can use \eqref{eq:app-spinsum} and \eqref{eq:app-AB}:
\begin{equation}
\mathcal G_{\rm el}(y)\supset\frac12\,\Gamma\!\left(-\tfrac52\right)D_{\rm el}(s_*,y_*)\int ds\,\Big(A_*\delta+B_*(s-s_*)^2\Big)^{5/2}.
\end{equation}
We change variables to $s-s_*=\chi\sqrt{A_*\delta/B_*}$. A fixed interval in $s$ around $s_*$ then corresponds to $|\chi|\leq\Lambda$, with $\Lambda\propto\delta^{-1/2}$, and
\begin{equation}
\int ds\,\Big(A_*\delta+B_*(s-s_*)^2\Big)^{5/2}=\frac{(A_*\delta)^3}{\sqrt{B_*}}\int_{-\Lambda}^{\Lambda}d\chi\,(1+\chi^2)^{5/2}.
\end{equation}
At large $\chi$,
\begin{equation}
(1+\chi^2)^{5/2}=\chi^5+\tfrac52\chi^3+\tfrac{15}{8}\chi+\tfrac{5}{16}\chi^{-1}+O(\chi^{-3}).
\end{equation}
The positive powers of $\chi$ give terms polynomial in $\Lambda^2\propto\delta^{-1}$; multiplied by $\delta^3$ they are analytic in $\delta$. The $\chi^{-1}$ term gives $\tfrac58\log\Lambda=-\tfrac{5}{16}\log\delta+\dots$. The non-analytic part is therefore
\begin{equation}
\int ds\,\Big(A_*\delta+B_*(s-s_*)^2\Big)^{5/2}\supset-\frac{5}{16}\,\frac{A_*^3}{\sqrt{B_*}}\,\delta^3\log\delta .
\end{equation}
Corrections to the quadratic form \eqref{eq:app-AB}, the $O(1-r)$ corrections in \eqref{eq:app-spinsum}, and the variation of $D_{\rm el}$ near $s_*$ contribute either odd powers of $\chi$, which cancel in the symmetric integral, or terms of relative order $\delta$. They affect only $\delta^4\log\delta$ and higher. Collecting the factors,
\begin{equation}
\mathcal G_{\rm el}(y)=K_{\rm el}\,\delta^3\log\delta+\cdots,
\qquad
K_{\rm el}=\frac12\left(-\frac{8\sqrt\pi}{15}\right)\left(-\frac{5}{16}\right)D_{\rm el}(s_*,y_*)\frac{A_*^3}{\sqrt{B_*}}
=\frac{\sqrt\pi}{12}\,D_{\rm el}(s_*,y_*)\,\frac{A_*^3}{\sqrt{B_*}} .
\end{equation}
Using \eqref{eq:app-AB} for $B_*$ gives the second form in \eqref{eq:Kelastic},
\begin{equation}
K_{\rm el}=\frac{\sqrt\pi}{12}\,D_{\rm el}(s_*,y_*)\,A_*^{5/2}\sqrt{\frac{2y_*}{y_{\rm el}''(s_*)}} .
\end{equation}
The half-integer power of the spin sum combines with the width $\delta^{1/2}$ of the energy integral into the integer power $\delta^3$, which is why the singularity is logarithmic.

\section{Gravitational scattering}
We study how the locality equations change when a massless graviton is exchanged. We work at tree level in the light sector (leading order in Newton's constant, $G$), in $d>4$, with a gap $M$ below which only the graviton propagates. We see that (i) the graviton touches exactly one locality constraint, $W_{-1,2}=0$, and leaves $\mathcal G_{\ge3}(y)=0$ intact, (ii) the obstruction to $W_{-1,2}$ comes from a specific large-spin tail, which we identify, and (iii) once this tail is subtracted, $W_{-1,2}=0$ holds as a convergent constraint. Finally, we comment on black-hole formation, which locality alone cannot detect.
\paragraph{(i) Which locality constraints feel the graviton.}
Graviton exchange between scalars is
\begin{equation}
\mathcal M_{\rm grav}=8\pi G\Big(\frac{tu}{s}+\frac{su}{t}+\frac{st}{u}\Big)=-8\pi G\,\frac{x^2}{y}=-8\pi G\,\frac{x}{a}.
\end{equation}
At fixed $a=y/x$ the crossing-symmetric dispersion relation gives one sum rule for each power of $x$,
\begin{equation}
T(s,t)=\sum_n x^n\,T_n(a),\qquad T_n(a)=\sum_q W_{n-q,q}\,a^q ,
\end{equation}
where $W_{p,q}$ is the coefficient of $x^py^q$. The locality coefficients are $W_{-1,m}=[a^m]\,T_{m-1}(a)$, and the graviton contributes $-8\pi G/a$ to $T_1(a)$. Two consequences follow.
\begin{itemize}
\item For $m\ge3$, $W_{-1,m}$ lies in $T_n(a)$ with $n\ge2$. These sum rules contain no graviton, and their spectral sums converge whenever the amplitude grows more slowly than $s^2$ at fixed $t<0$ \cite{Caron-Huot:2020cmc,Caron-Huot:2021rmr}. Hence $\mathcal G_{\ge3}(y)\equiv\sum_{m\ge3}y^mW_{-1,m}=0$, and the singularity analysis of Section~\ref{sec:QFT} goes through unchanged.
\item $W_{-1,2}=[a^2]\,T_1(a)$ lies in the same sum rule as the graviton:
\begin{equation}
T_1(a)=-\frac{8\pi G}{a}+W_{1,0}+W_{0,1}\,a+\underbrace{W_{-1,2}}_{=0}\,a^2+\underbrace{W_{-2,3}}_{=0}\,a^3+\dots=\Big\langle\frac{2\sigma-3a}{\sigma^4}\,P_J\big(\cdots\big)\Big\rangle .
\label{eq:short-n1}
\end{equation}
Every term on the right is a polynomial in $a$, so the $1/a$ can only come from an infinite tail of spins. Because of that tail, the term-by-term expansion in $a$ that defines $W_{-1,2}$, and likewise $W_{-2,3},\dots$, diverges.
\end{itemize}
In the language of the main text, (\ref{eq:short-n1}) has a known singularity at $a=0$, and the spectrum must contain a specific tail to produce it. Häring and Zhiboedov showed \cite{Haring:2024wyz} that this tail is $\mathrm{Im}\,a(b)\propto G\,b^{4-d}$ at large impact parameter.
 
\paragraph{(ii) The tail that obstructs $W_{-1,2}$.}
The pole $1/a$ cannot come from any finite part of the spectrum, only from the region of large $\sigma$. There the crossed variable on the contour is $s_+=\frac{\sigma}{2}\big(\sqrt{1+4\eta}-1\big)=a+O(\sigma^{-1})$, so the crossing-symmetric sum rule (\ref{eq:short-n1}) probes the amplitude at fixed momentum transfer $t=a$, and its large-$\sigma$ part coincides with the fixed-$t$ dispersion relation. This allows us to use the impact-parameter analysis of \cite{Haring:2024wyz}, which is formulated at fixed $t$. In impact-parameter space it reads
\begin{equation}
\frac{8\pi G}{q^2}=\frac4\pi\int d^{d-2}b\;e^{i\mathbf q\cdot\mathbf b}\int\frac{ds}{s^2}\,\big[1-\mathrm{Re}\,S(s,b)\big].
\end{equation}
Two mechanisms can supply the tail.
\begin{itemize}
\item \emph{Eikonal (gravity, universal at large $b$).} Take $S=e^{2i\delta}$ with $\delta=\kappa s/b^{d-4}$, where $\kappa\propto G$ is fixed by the tree amplitude. Then $\int\frac{ds}{s^2}(1-\cos2\delta)=\pi\kappa\,b^{4-d}$, whose Fourier transform is exactly $8\pi G/q^2$ \cite{Haring:2024wyz}. The $O(G)$ pole comes from the strongly coupled region $\delta\gtrsim1$, i.e.\ $s\gtrsim b^{d-4}/\kappa$, and it diverges from $b\to\infty$.
\item \emph{Regge tower (tree-level string).} Here $\mathrm{Im}\,\mathcal M\sim s^{2+2t}$, and $\int ds\,s^{-1+2t}\sim1/(-t)$. The divergence comes from $s\to\infty$, through levels whose strings have spread to $b^2\simeq\alpha'\log s$.
\end{itemize}
The tower reaches impact parameter $b$ only at $s\sim e^{b^2/\alpha'}$, whereas the eikonal reaches it at $s\sim b^{d-4}/G$. The eikonal therefore builds the large-$b$ tail whenever $G\neq0$. The tower dominates for $b\lesssim\ell_s\log^{1/2}(1/g_s^2)$, and it does everything in the tree-level limit $g_s\to0$ \cite{Haring:2024wyz,Amati:1987wq}.
The divergence of the naive $W_{-1,2}$ moment is caused by a universal, explicitly known piece of the spectrum: the eikonal at large $b$, or the Regge tail of the tower at tree level.
 
\paragraph{(iii) Restoring $W_{-1,2}=0$.}
We test this on a fully crossing-symmetric dressing of Virasoro--Shapiro, $\mathcal M=x^2f_{\rm VS}=-x^2/y+x^2(2\zeta(3)+\dots)$, in units $8\pi G=1$ and $\alpha'=4$. Locality requires the $n=1$ sum rule to equal $-1/a$ exactly and the $n=2$ sum rule to equal $2\zeta(3)$. As a sum over string levels $N$, the order-$x^n$ sum rule is $T_n(a)=\sum_NR_N(s_+)\,(2N-3a)(N-a)^{n-1}/N^{3n+1}$, where $R_N$ is the residue at $s_1=N$.
\begin{itemize}
\item $T_2(a)=2\zeta(3)$ for all $a$, to $10^{-11}$. So $W_{-1,3}=0$ holds without any special treatment.
\item The naive $W_{-1,2}$ moment of $T_1$ diverges like $\log^3N$: it is $25$, $170$ and $535$ for $N\le10$, $10^2$ and $10^3$.
\item Subtract the universal tail $k^{\rm tail}_N=2N^{-1+2a}/\Gamma(1+a)^2$ and add back its sum. This gives
\begin{equation}
T_1(a)=\underbrace{\sum_N\big[k_N(a)-k_N^{\rm tail}(a)\big]}_{\text{analytic at }a=0}+\underbrace{\frac{2\zeta(1-2a)}{\Gamma(1+a)^2}}_{-1/a\,+\,\text{analytic}}=-\frac1a .
\end{equation}
Each locality constraint becomes a convergent balance between the finite-spin spectrum and the tail. 
\end{itemize}
So locality survives the graviton pole. $W_{-1,2}=0$ holds once the tail that builds the pole is subtracted. In real gravity that tail is the eikonal and its pole part is fixed above, while its regular part still has to be computed with the exact crossing-symmetric kernel.
 
\paragraph{What locality cannot see: black holes.}
Black holes form for $b\lesssim R_s(\sqrt s)$, i.e.\ $s\gtrsim s_{\rm BH}\propto b^{2(d-3)}/G^2$, which lies deep inside the eikonal region: $s_{\rm BH}/s_{\rm eik}\sim(b/\ell_P)^{d-2}$. All locality constraints are linear in $1-\mathrm{Re}\,S$, smeared over energy. Above $s_{\rm BH}$ a black disk ($S=0$) and an elastic eikonal ($1-\cos2\delta$, which oscillates rapidly around $1$) have the same average, so no linear constraint can tell them apart. Moreover, the black-hole region contributes only $O(G^2)$, in agreement with \cite{Haring:2024wyz}. The same holds for $\mathcal G_{\ge3}(y)$: its singularities are controlled by large spin at fixed energy, where a black hole occupies only $J\lesssim\sqrt s\,R_s/2$. Locality alone cannot force black-hole production. That requires non-linear input, as elastic unitarity was in Section~3. A toy version illustrates this. If $S(s,b)$ is analytic and bounded in the upper half-plane with $|S|\le1$, a phase that grows faster than $s$ can only come from zeros of $S$, i.e.\ dense narrow resonances. The post-Minkowskian phase becomes superlinear precisely at $b\sim R_s$, consistent with the picture of black holes as resonances in $2\to2$ scattering \cite{Giddings:2007qq}.
\section {Long-range Ising model}
In this appendix we apply the locality equations to the long-range Ising model (LRI) in $p=3$ dimensions at $O(\epsilon^4)$. Compared with the Wilson--Fisher analysis of Section~4, a new feature appears: two different families of operators, the double twists $[\phi\phi]_{n,\ell}$ and the quadruple twists $[\phi^4]_{n,\ell}$, enter the locality equations at the same order. The double-twist data at this order follow from a two-loop computation. We use them as input and ask what locality predicts for the quadruple twists. We then compare the predictions with a direct computation of the quadruple-twist data.  
We consider the LRI near its mean-field end, $s=(p+\epsilon)/2$, where
\begin{equation}
\Delta_\phi=\frac{p-s}{2}=\frac p4-\frac\epsilon4,\qquad \Delta_{\phi^3}=\frac{p+s}{2},\qquad \Delta_{\phi^2}=2\Delta_\phi+\frac\epsilon3+O(\epsilon^2).
\end{equation}
 As in Section~4, an operator of twist $\tau$ enters the generating function through $1/\Gamma^2(\Delta_\phi-\frac\tau2-k)$, multiplied by its squared OPE coefficient. Two families contribute at $O(\epsilon^4)$.
\begin{itemize}
\item Double twists $[\phi\phi]_{n,\ell}$, of twist $2\Delta_\phi+2n+\gamma_{n,\ell}$. The factor is $1/\Gamma^2(-n-k-\frac\gamma2)\simeq\frac14((n+k)!)^2\gamma^2$. Since $\gamma_{n,\ell}=O(\epsilon^2)$ for $\ell>0$, they enter through $a_{n,\ell}\gamma^2_{n,\ell}$ at $O(\epsilon^4)$, with $a_{n,\ell}$ the generalised-free-field (GFF) coefficient.
\item Quadruple twists $[\phi^4]_{n,\ell}$, of twist $4\Delta_\phi+2n=3+2n-\epsilon$. Here the factor $1/\Gamma^2(-\frac34-n-k)$ is finite, so these operators enter linearly, through their squared OPE coefficients summed over degenerate operators, $\lambda^2_{\phi\phi[\phi^4]_{n,\ell}}\equiv\sum_i\lambda^2_{\phi\phi[\phi^4]_{n,\ell,i}}$. These start at $O(\epsilon^4)$, because $\lambda_{\phi\phi[\phi^4]}=O(\epsilon^2)$ \cite{Behan:2023ile}.
\end{itemize}
The quadruple-twist data can also be computed directly. The exact OPE relation of \cite{Behan:2023ile}, which follows from the nonlocal equation of motion, expresses $\lambda_{\phi\phi[\phi^4]}$ in terms of $\lambda_{\phi^3\phi[\phi^4]}$ and the one-loop anomalous dimensions. Both are obtained from the one-loop mixing of the four-particle states, in which a pair of particles is projected onto the $\phi^2$ family. For $n=0$ the operators are collinear and the computation reduces to $SL(2)$ \cite{Ghosh:2026gku}. For $n\ge1$ we used the full three-dimensional Fock space of four scalars of weight $\frac34$, with exact conformal inner products. The result has the form
\begin{equation}
\lambda^2_{\phi\phi[\phi^4]_{n,\ell}}=\epsilon^4\,C(n,\ell)\,a^{\rm GFF}_{n,\ell}\big(\tfrac34,\tfrac94\big)\,\tfrac43\big(v_{12}+2\,\mathcal C\big),\qquad
v_{12}=\frac{(\frac14)_n\,(\frac34)_{n+\ell}}{(\frac74)_n\,(\frac94)_{n+\ell}},
\end{equation}
where $C(n,\ell)$ and the mixed GFF coefficient $a^{\rm GFF}_{n,\ell}(\frac34,\frac94)$ are known Gamma-function ratios. The term $v_{12}$ gives large spin exponent $\ell^{-3/2+\mathbb Z}$, whereas the overlap $\mathcal C$ gives  $\ell^{-3+\mathbb Z}$.
 The locality equations only see the large-spin expansions of the data. We write, for every tower,
\begin{align}
a_{n,\ell}\gamma_{n,\ell}^2\Big|_{\epsilon^4}&=\epsilon^4\,4^{-\ell}\,\ell^{-3}\sum_{q\ge0}d_{n,q}\,\ell^{-q},\label{eq:LRIdbl}\\
\lambda^2_{\phi\phi[\phi^4]_{n,\ell}}&=\epsilon^4\,4^{-\ell}\Big[\underbrace{\ell^{-3/2}\sum_{q\ge0}u_{n,q}\,\ell^{-q}}_{U\text{-part}}+\underbrace{\ell^{-3}\sum_{q\ge0}v_{n,q}\,\ell^{-q}}_{V\text{-part}}\Big].\label{eq:LRIquad}
\end{align}
The coefficients $u_{n,q}$, $v_{n,q}$ are the unknowns that locality will constrain. Their poles sit on different lattices: the $U$-part shares its poles with the double twists, whose data we know, while the $V$-part shares them only with itself. We will also see that locality allows no large-spin powers other than these two families. The two loop anomalous dimension of double twist operator takes the following form,
\begin{equation}
\;\gamma_{n,\ell}=-\frac{\epsilon^2}{9}\,\frac{(-1)^n\,\Gamma(\frac p2)^2}{n!\,\Gamma(\frac p2-n)}\,\frac{\Gamma(n+\ell)}{\Gamma(\frac p2+n+\ell)}+O(\epsilon^3)\;
\label{eq:LRIgamma}
\end{equation}

Each term of (\ref{eq:LRIdbl}) and (\ref{eq:LRIquad}) produces, at descendant level $k$ of tower $n$, a simple pole at
\begin{equation}
y=\tau_k\,s_2\,(\tau_k+s_2),
\end{equation}
where $\tau_k=\frac\tau2+k-\frac{2\Delta_\phi}3$ depends only on $K\equiv n+k$, and $s_2$ is fixed by the large-spin order $q$. With $\Delta_\phi=\frac34$ the three families sit at
\begin{equation}
\begin{array}{lll}
\text{double twists }D(K,q):&\tau_k=\frac14+K,& s_2=1+\frac q2,\\[2pt]
U\text{-part }Q_U(K,q):&\tau_k=1+K,& s_2=\frac14+\frac q2,\\[2pt]
V\text{-part }Q_V(K,q):&\tau_k=1+K,& s_2=1+\frac q2.
\end{array}
\end{equation}
Since $y$ is symmetric under $\tau_k\leftrightarrow s_2$, two poles collide whenever their pairs $\{\tau_k,s_2\}$ coincide as sets. This gives three structural facts.
\begin{enumerate}
\item $U$ is dual to the double twists. For even orders,
\begin{equation}
D(K,2j)\equiv Q_U(j,2K),\qquad y=\big(\tfrac14+K\big)\big(1+j\big)\big(\tfrac54+K+j\big).
\label{eq:LRIdual}
\end{equation}
The order-$\ell^{-2j}$ term of double-twist tower $K$ sits on the same point as the order-$\ell^{-2K}$ term of quadruple-twist tower $j$. Tower index and large-spin order are exchanged.
\item $V$ is self-dual. For even orders, $Q_V(K,2j)\equiv Q_V(j,2K)$. On the diagonal $K=j$ one has $\tau_k=s_2$, i.e.\ $z=2$, and the kernel factor $(2-z)$ removes the pole, as at $y_2=\frac{128}{27}$ in Section~4.1 and on the diagonal of Section~4.4.1.
\item Odd orders are isolated. For odd $q$ the points of the three families are not shared with any other family. The $U$- and double-twist points have no kernel zero, since $\tau_k-s_2$ is never an integer.
\end{enumerate}
Each point gives one linear equation: the sum of the residues of all its members must vanish. Suppose $\lambda^2_{\phi\phi[\phi^4]}$ contained a family $4^{-\ell}\ell^\beta$ with $\beta\notin\frac12\mathbb Z$. All its poles would be isolated, and the equations, solved order by order from $q=0$, would force all its coefficients to vanish. Locality therefore allows only $\ell^{-3/2+\mathbb Z}$, which is tied to the double twists by (\ref{eq:LRIdual}), and $\ell^{\mathbb Z}$, which is self-dual. Truncating to towers $n\le L$ and orders $q\le2L+1$, the number of free parameters, predicted from the structure above and confirmed by the numerical rank of the full linear system, is:
\begin{center}
\begin{tabular}{lc}
\hline
Quadrupole twist data & free parameters  \\
\hline
$U$  & 0 \\
$V$  & $\frac{(L+1)(L+2)}2$\\
\hline
\end{tabular}
\end{center}
The locality predictions agree with the direct computation of the quadruple-twist data.
\bibliographystyle{JHEP}
\bibliography{ref}
 
 \end{document}